\documentclass[aps,prb,twocolumn,10pt,amsmath,amssymb]{revtex4-2}

\usepackage{dcolumn,booktabs}
\usepackage{bm}
\usepackage{microtype}
\usepackage[hidelinks]{hyperref}
\newcommand{\doijournal}[2]{\href{https://doi.org/#1}{#2}}
\usepackage{graphicx}

\begin{document}
\lefthyphenmin=3
\righthyphenmin=3

\title{Optical selection of hidden electronic chirality in twisted bilayer graphene}

\author{Nobuhiko Yokoshi}
\affiliation{Department of Physics and Electronics, Osaka Metropolitan University,
1-1 Gakuen-cho, Sakai, Osaka 599-8531, Japan}

\date{\today}

\begin{abstract}
When electrons circulate in opposite directions around neighboring sites, their orbital moments can cancel. In twisted bilayer graphene, we quantify this hidden chirality by the difference in circulation around the AB and BA stackings. We show that two optical modes with identical linear polarization and windings differing by three drive a staggered interlayer tunneling phase. Shifting their relative optical phase by $\pi$ reverses the induced circulation. In our Landau theory, the tunneling phase is a collective coordinate. As its stiffness decreases, the same optical force induces a larger circulation difference. A sublattice splitting in one layer couples this coordinate to a net orbital moment. Moving the splitting between layers reverses the moment at fixed tunneling phase. Hidden chirality can thus mediate optical control of orbital magnetism in compensated materials without spontaneous~chiral~ordering.
\end{abstract}

\maketitle
Local current loops can retain a definite handedness even when their orbital moments cancel \cite{Haldane1988PRL2015,Varma2014JPCM505701,Pershoguba2013PRL047005,Nagaosa2010RMP,Xiao2010RMP}. In twisted bilayer graphene (TBG), a valley-polarized state can also support compensating loops \cite{LiuDai2021}. Opposite circulations alone therefore do not identify the electronic state that produced them. Structured light offers a complementary probe at fixed twist angle and filling, two parameters that govern moir\'e electronic phases \cite{Andrei2021NRM,Balents2020NatPhys,Dean2013Nature12186,Ponomarenko2013Nature12187,Cao2018CI,Cao2018SC,Yankowitz2019Science,Oh2021Nature,Sharpe2019Scienceaaw3780,Nuckolls2020Nature}. Earlier work used two modes with a winding difference of three to probe a twist-dependent geometric loop phase through a helicity-dependent photocurrent \cite{Yokoshi2026PRB}. We seek to control the handedness of the electronic currents themselves.

\begin{figure}[t]
\centering
\includegraphics[width=\linewidth]{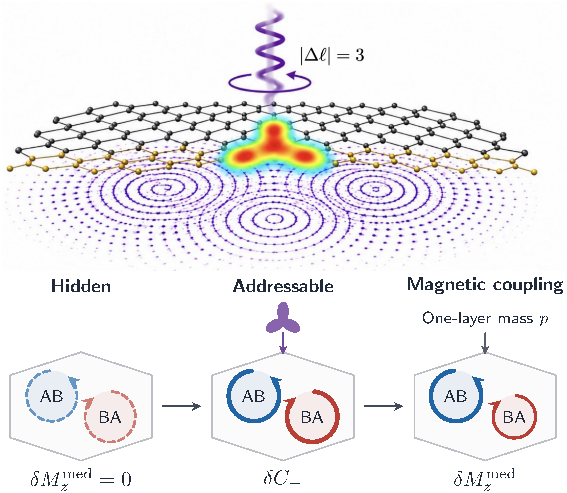}
\caption{Hidden circulation and magnetic coupling. The helix represents optical phase and the lobes show angular interference. The moir\'e cell is enlarged for clarity. Dashed loops indicate a possible current pattern. The lower row shows the optically induced circulation difference $\delta C_-$ and the orbital moment $\delta M_z^{\rm med}$ allowed by a sublattice splitting $2p$ in one layer.}
\label{fig:fig1}
\end{figure}

In ideal TBG, a twofold rotation about the in-plane $x$ axis reverses the circulation difference between the Bernal stackings AB and BA. The same rotation leaves a uniform valley imbalance unchanged. As in compensated magnets \cite{Ohlendorf2026PRL,Tzschaschel2017PRB}, optical excitation and magnetic detection can obey different selection rules (Fig.~\ref{fig:fig1}). We identify the AB--BA circulation difference as a microscopic measure of hidden electronic chirality. Two optical modes with the same linear polarization drive a staggered tunneling phase. Their relative phase selects the sign of the resulting circulation difference. Moving a uniform sublattice mass from one layer to the other reverses the orbital moment induced by a fixed chiral source. A fixed valley bias produces the same moment in both configurations.

\textit{Microscopic chiral coordinate.---} Let $\bm j$ be the in-plane charge current density summed over both layers. With elementary charge $e>0$, Dirac velocity $v_F$, and $\widetilde{\bm j}=\bm j/(ev_F)$, we define
\begin{equation}
C_\pm=\frac{L_M}{2}\left(\oint_{\rm AB}\widetilde{\bm j}\cdot d\bm r
\pm\oint_{\rm BA}\widetilde{\bm j}\cdot d\bm r\right).
\label{eq:circulation}
\end{equation}
Both contours are counterclockwise circles of radius $R=0.12L_M$, where $L_M$ is the moir\'e period. The half-sum $C_+$ measures the common circulation and the half-difference $C_-$ the staggered circulation. The two integrals have opposite signs if and only if $|C_-|>|C_+|$. Exact compensation on these contours requires $C_+=0$. When the common component dominates, both circulations have the same sign even for nonzero $C_-$. These local integrals do not determine the orbital moment of the entire cell, which we calculate separately.

We introduce a staggered tunneling phase in the Bistritzer--MacDonald (BM) model \cite{Bistritzer2011PNAS}. At twist angle $\theta$, the moir\'e period is $L_M=a_{\rm gr}/[2\sin(\theta/2)]$, with graphene lattice constant $a_{\rm gr}$. The unperturbed bottom--top tunneling block is $T_0(\bm r)=\sum_{j=1}^3 T_j e^{i\bm q_j\cdot\bm r}$, where $T_j$ acts on the sublattices and $\bm q_j$ is an interlayer momentum transfer of magnitude $k_\theta=4\pi/(3L_M)$. The cyclic differences $\bm q_{j+1}-\bm q_j$ (with $\bm q_4=\bm q_1$) give the moir\'e reciprocal vectors $\bm G_j$. We vary only the phase, setting $T_\Phi=e^{i\Phi f_-(\bm r)}T_0$ with $f_-=2\sum_{j=1}^3\sin(\bm G_j\cdot\bm r)/(3\sqrt3)$. The dimensionless coordinate $\Phi$ is odd under time reversal. The reciprocal vectors are related by the threefold rotation $C_3$ about the out-of-plane $z$ axis, and $f_-({\rm AB})=+1$, $f_-({\rm BA})=-1$.

For the Hamiltonian $H(\Phi)$ we define $H_0=H(0)$ and the chiral vertex $\Lambda=-D$, where $D=\partial_\Phi H|_{\Phi=0}$. The many-body operator $\hat\Lambda$ measures interlayer particle transfer weighted by $f_-$, in energy units. For $N_M$ moir\'e unit cells, the conjugate force per cell at $\Phi=0$ is $q_\Phi=\langle\hat\Lambda\rangle/N_M$. At finite $\Phi$ the force vertex is $-\partial_\Phi H(\Phi)$.

\begin{figure*}[t]
\centering
\includegraphics[width=.98\textwidth]{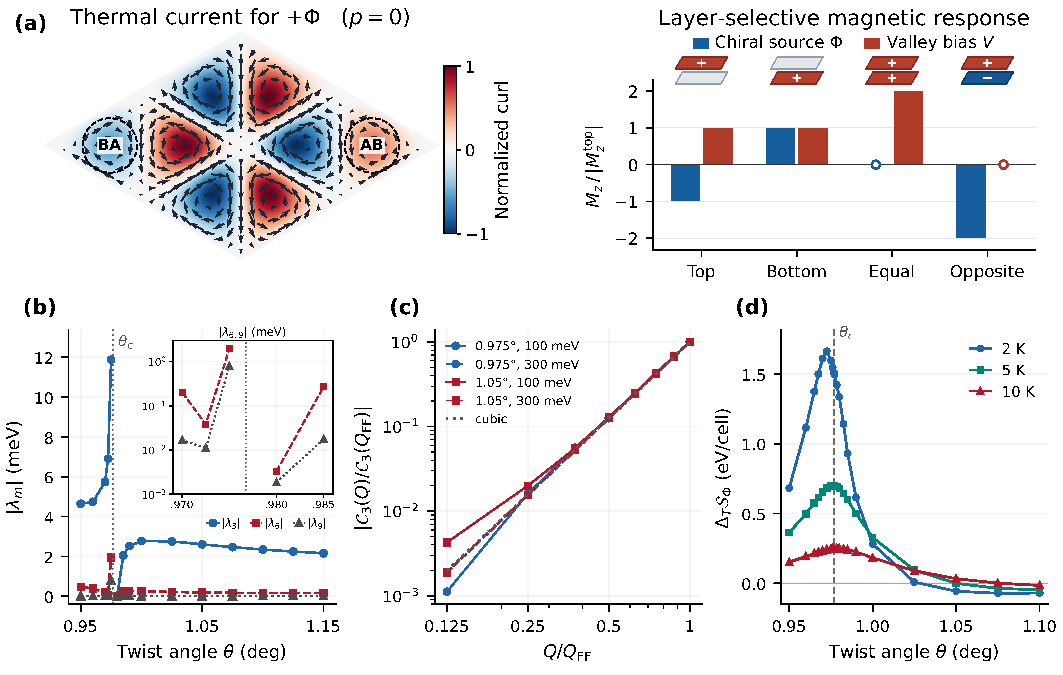}
\caption{Microscopic origin of the chiral response. (a) Left, transverse part of $\partial_\Phi\bm j$ (arrows) and its normalized curl (color) at zero mass. Dashed circles mark the contours. Right, orbital moments for each source normalized by the magnitude for a top-layer mass. The layer symbols denote $+p$, $-p$, or zero (gray), with $p=0.5\,\mathrm{meV}$. Open circles mark symmetry-enforced zeros. Both plots use $\theta_2$. (b) Vertex harmonics at $k/k_\theta=0.15$. The inset shows $|\lambda_6|$ and $|\lambda_9|$ on a logarithmic scale. (c) Helicity-even force harmonic normalized at the far-field limit $Q_{\rm FF}$. The dotted line shows $(Q/Q_{\rm FF})^3$. Panels (a) and (c) are at neutrality and $10\,\mathrm K$. In (c), the optical and dc widths are $\Gamma_{\rm opt}=\gamma=5\,\mathrm{meV}$ and the numerical aperture is $0.8$. (d) Cooling-induced softening $\Delta_T\mathcal S_\Phi=\mathcal S_\Phi(\theta,T)-\mathcal S_\Phi(\theta,20\,\mathrm K)$ at neutrality. Vertical lines in (b,d) mark the crossing angle $\theta_c$.}
\label{fig:fig2}
\end{figure*}

Summing the current response over the full moir\'e Brillouin zone (BZ) gives opposite circulations around AB and BA in the massless bilayer [Fig.~\ref{fig:fig2}(a)]. At charge neutrality and $10\,\mathrm K$, the slopes $c_-=\partial_\Phi C_-|_0$ are $0.0155$ and $0.00890$ at $\theta_1=0.975^\circ$ and $\theta_2=1.05^\circ$, respectively. Symmetry gives $\partial_\Phi C_+|_0=0$. Reversing $\Phi$ at fixed twist reverses both circulations. The finite $c_-$ at neutrality relies on particle--hole asymmetry. Omitting the relative rotation of the two layers' Dirac matrices restores particle--hole symmetry in the massless BM model and forces $c_-=0$.

The signed sublattice masses $p_t,p_b$ act on the top and bottom layers, respectively. With $\tau_z=+1$ on the top layer and $\sigma_z=+1$ on sublattice A, the mass term is
\begin{equation}
H_p=(p_s+p_a\tau_z)\sigma_z,\qquad p_{s,a}=(p_t\pm p_b)/2 .
\label{eq:mass}
\end{equation}
A substrate on one side can induce a uniform mass $(p_t,p_b)=(p,0)$, shifting the top-layer A and B levels by $+p$ and $-p$ \cite{LiuDai2020npj}. We compare the response to $\Phi$ with that to an equilibrium valley bias $-\xi V$ in valley $\xi=\pm1$.

Under twofold rotations about the $x$ and $z$ axes, $(C_{2x},C_{2z})$, the chiral source $\Phi$ and the circulation difference $C_-$ share the parities $(-,-)$. The valley bias $V$ has parities $(+,-)$ and the out-of-plane orbital moment per cell $M_z$ has parities $(-,+)$. In the massless bilayer, $C_{2x}$ therefore forbids a linear response of $C_-$ to $V$. The rotation $C_{2y}=C_{2z}C_{2x}$ exchanges the masses, preserves $\Phi$, and reverses $V$ and $M_z$. For each source $X$ acting alone, define $g_X=\partial_X(M_z/\mu_B)|_0$, with $\mu_B$ the Bohr magneton. For uniform masses,
\begin{align}
g_\Phi(p_b,p_t)&=-g_\Phi(p_t,p_b),\nonumber\\
g_V(p_b,p_t)&=+g_V(p_t,p_b).
\label{eq:swap}
\end{align}
Under $C_{2y}$, $C_-$ is even and $C_+$ is odd. Unequal layer masses can therefore add a common circulation to the staggered response. For equal masses, $C_{2y}$ enforces $g_\Phi=0$. For equal and opposite masses, $C_{2x}$ enforces $g_V=0$. These zeros persist at finite mass as long as the corresponding rotation remains a symmetry. Periodic potentials at an interface between graphene and hexagonal boron nitride (hBN) \cite{Jung2017,Shi2021} can lift either zero even when the uniform masses are unchanged. The layer-exchange relations in Eq.~\eqref{eq:swap} hold if the substrate potentials in the two structures are also related by $C_{2y}$.

We calculate the orbital moment including the Berry-curvature contribution \cite{Xiao2010RMP}. In Fig.~\ref{fig:fig2}(a), moving the mass between layers at fixed $\Phi$ reverses the moment and leaves the circulation difference unchanged. At fixed $V$ the moment retains its sign and magnitude. An optically induced valley bias that changes sign on layer exchange can mimic the chiral response. Equal and opposite masses suppress this contribution when $C_{2x}$ is preserved.

Extended interactions between moir\'e orbitals allow complex bond amplitudes \cite{LiuDai2021,Po2018PRX,YuanFu2018PRB,Koshino2018PRX}. We describe the collective response with a single Landau coordinate $\Phi$. The band calculation gives the electronic contribution to the stiffness of $\Phi$. The full stiffness also depends on interactions \cite{ChaikinLubensky1995}. The response can be finite even without spontaneous chiral order.

\textit{Electronic softening.---} For the linear source $H_0+\Phi D$, the static electronic response reduces the stiffness by
\begin{equation}
\Pi_D=\frac1{N_M}\sum_{mn\bm k}\frac{f(\varepsilon_{m\bm k})-f(\varepsilon_{n\bm k})}{\varepsilon_{n\bm k}-\varepsilon_{m\bm k}}|D_{mn}(\bm k)|^2.
\label{eq:bubble}
\end{equation}
Here $m,n$ label bands, $\varepsilon_{n\bm k}$ is a band energy, and $\bm k$ lies in the moir\'e BZ. The matrix elements $D_{mn}$ are taken between Bloch eigenstates of $H_0$. Spin and valley sums are implicit. The Fermi distribution function $f$ depends on the chemical potential $\mu$ and temperature $T$. Varying the tunneling phase at fixed magnitude adds the contact term $D_2=\partial_\Phi^2 H|_0$. At fixed filling, the electronic softening is $\mathcal S_\Phi=-\partial_\Phi^2 F_{\rm el}|_0=\Pi_D-\langle D_2\rangle$, with canonical electronic free energy $F_{\rm el}$ and contact expectation value $\langle D_2\rangle$ both per cell. Time reversal eliminates the density correction at $\Phi=0$. For the linear source, $\partial_\Phi q_\Phi|_0=\Pi_D$ at fixed filling.

The band-diagonal vertex $\Lambda_{n\bm k}=\langle n\bm k|\Lambda|n\bm k\rangle$ is invariant under $C_3$ and odd under $C_{2x}$. On a ring of radius $k=|\bm k-\bm k_\Gamma|$ about the zone center $\Gamma$, let $\varphi_k$ denote the polar angle and $\Lambda(k,\varphi_k)$ the diagonal vertex of the tracked band. For integer $m$, the Fourier coefficients are $\lambda_m(k)=(2\pi)^{-1}\int_0^{2\pi}d\varphi_k\,\Lambda(k,\varphi_k)e^{-im\varphi_k}$. The leading analytic term for a nondegenerate band is proportional to $k^3\sin3\varphi_k$.
Starting from the upper flat band at $\theta_2$, we track its evolution by wave-function overlap. The third harmonic of the vertex grows near $\theta_c\simeq0.977^\circ$ [Fig.~\ref{fig:fig2}(b)]. Here the two central bands of the ideal BM model cross at $\Gamma$, where their opposite $C_{2x}$ eigenvalues forbid hybridization. At degeneracy the single-band vertex depends on the basis. The softening is basis independent and includes both bands over the full BZ. At neutrality the cooling-induced softening reaches $1.66$\,eV/cell at 2\,K near the crossing and broadens on warming [Fig.~\ref{fig:fig2}(d)]. The divided difference in Eq.~\eqref{eq:bubble} remains bounded at degeneracy, approaching $-f'\leq(4k_BT)^{-1}$, where $f'=df/d\varepsilon$ and $k_B$ is Boltzmann's constant. The crossing need not be a collective critical point.

\begin{figure*}[t]
\centering
\includegraphics[width=.96\textwidth]{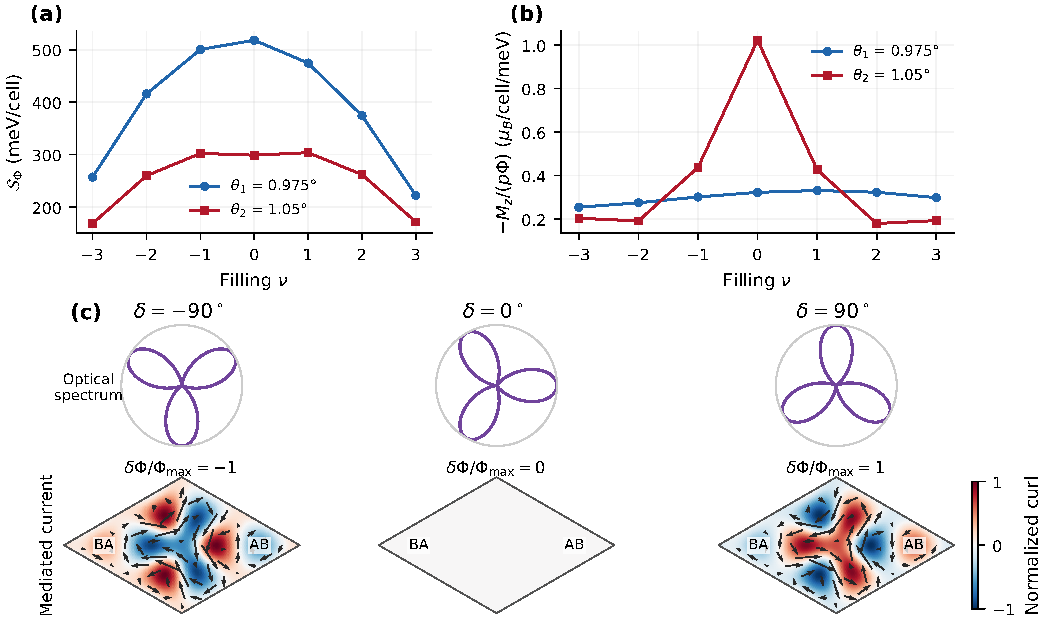}
\caption{Material and optical control at $10\,\mathrm{K}$. (a) Electronic softening at fixed tunneling magnitude and $p=0$. (b) The negative of the magnetic conversion coefficient for the top-layer mass of Fig.~\ref{fig:fig2}(a). (c) Phase control at $\theta_2$ and neutrality for the same mass and $\hbar\omega=300\,\mathrm{meV}$. Top, normalized angular intensity $1+\cos(3\varphi_Q+\delta)$ for modes of winding $\ell=0,3$ with equal amplitudes at fixed $Q$. Here $Q$ and $\varphi_Q$ are the magnitude and azimuth of the in-plane wave vector, and $\delta$ is the relative phase. Bottom, transverse mediated current and its normalized curl for the sine component of the drive. The induced phase $\delta\Phi$ is scaled by $\Phi_{\max}=\max_\delta|\delta\Phi|$. The mediated current vanishes in the central map.}
\label{fig:fig3}
\end{figure*}

At fixed tunneling magnitude, $\mathcal S_\Phi$ is larger at $\theta_1$ than at $\theta_2$ for every integer filling $\nu=-3,\ldots,3$ in Fig.~\ref{fig:fig3}(a). Here $\nu$ counts excess electrons per cell. At neutrality the contact term reduces the contrast from $0.51$ to $0.22\,\mathrm{eV/cell}$. The intraband term accounts for $0.16\,\mathrm{eV/cell}$ of this difference. At $\theta_1$, more states are thermally active, offsetting the smaller weighted mean of $|\Lambda_{n\bm k}|^2$. Lattice relaxation, local variations in twist angle, and strain can modify this contrast \cite{NamKoshino2017PRB,GuineaWalet2019PRB,KoshinoNam2020PRB,Kazmierczak2021NatMater,Bi2019PRB}. Twist variations also affect the average susceptibility. In one relaxation model at zero mass, $0.1\%$ heterostrain reverses the softening contrast at neutrality while preserving compensation \cite{supplement}.

\textit{Magnetic conversion and collective response.---} For a top-layer mass, $C_{2z}\mathcal T$ (time reversal $\mathcal T$) reverses $p$ and $M_z$ at fixed $\Phi$. Thus $g\equiv g_\Phi(p,0)$ is odd in $p$ while the electronic curvature is even. Writing $\mathcal T_{M\Phi}=\partial_p\partial_\Phi M_z|_0$ gives $\mu_B g=p\mathcal T_{M\Phi}+O(p^3)$.
At neutrality we estimate $\mathcal T_{M\Phi}$ to be $-0.32$ and $-1.02$ $\mu_B/({\rm cell}\,\mathrm{meV})$ at $\theta_1$ and $\theta_2$, respectively [Fig.~\ref{fig:fig3}(b)]. Near neutrality the smaller angle gives stronger softening but weaker magnetic conversion. At $\nu=\pm2,\pm3$ both effects are stronger at the smaller angle. The mass used in Fig.~\ref{fig:fig3}(b) changes the electronic curvature by less than $0.2\%$ at both angles \cite{supplement}. Spatial variations in the sign of $p$ can weaken the magnetic signal without changing this curvature to first order.

On the stable symmetric branch the relaxed Landau energy per cell is
\begin{equation}
 F=\tfrac12 r\Phi^2+\tfrac14 b\Phi^4-(h_L+g b_z)\Phi+\cdots .
\label{eq:F}
\end{equation}
Here $r>0$ is the stiffness including magnetic relaxation, $b>0$ is the quartic coefficient, $b_z=\mu_B B_z$ is the out-of-plane magnetic field $B_z$ in energy units, and $h_L$ is the optical force per cell. Terms independent of $\Phi$ are omitted. At $p=0$ the relaxed stiffness is $r=r_{\rm reg}-\mathcal S_\Phi$, where $r_{\rm reg}$ is the regular stiffness for the chosen deformation. For a linear source, $\mathcal S_\Phi=\Pi_D$. At zero magnetic field and for $b(h_L/r)^2\ll r$, a single mode gives
\begin{equation}
\delta C_-^{\rm med}=c_-\chi_\Phi h_L,\qquad
\delta M_z^{\rm med}=\mu_B g\chi_\Phi h_L,
\label{eq:central}
\end{equation}
where $\chi_\Phi=1/r$ and $c_-$ is evaluated at the applied mass. The superscript $\mathrm{med}$ denotes the contribution mediated by $\Phi$. Both responses share the same amplification.

\textit{Winding-selected optical drive.---} Optical vortices carry orbital angular momentum \cite{Allen1992PRA,YaoPadgett2011AOP,Zhao2025Nanophotonics4311} and influence electronic transitions and transport \cite{Quinteiro2010PRB,Watzel2016SciRep,Quinteiro2022RMP035003} in graphene, other two-dimensional materials, and magnets \cite{Farias2013EPJB,Ishii2019JPCS_OV_TMD,Saito2021PCCP17271,Goto2021NJP_OAM_SpinSpin}. The chiral vertex also determines the optical force. From $-\partial_\Phi H|_0=\Lambda$ we obtain $h_L=N_M^{-1}\sum_{\bm k}{\rm Tr}(\Lambda\,\delta\rho)$, where $\delta\rho$ is the phase-selected change in the dc density matrix at $\Phi=0$, including spin and valley. The trace is basis independent at degeneracy. We estimate the force in the rotating-wave approximation using optical Bloch equations with phenomenological optical and dc relaxation widths $\Gamma_{\rm opt}$ and $\gamma$. We retain coherences at the in-plane optical wave vector $\bm Q$, of magnitude $Q$ and azimuth $\varphi_Q$.

Averaging the BZ force kernel over opposite helicities gives $K_{\rm even}(Q,\varphi_Q;\omega)$ per spin and valley at angular frequency $\omega$. The far-field bound is $Q_{\rm FF}={\rm NA}\,\omega/c$, with numerical aperture NA and light speed $c$. The angular harmonics are $\mathcal C_m=(2\pi)^{-1}\int_0^{2\pi}d\varphi_Q\,K_{\rm even}e^{-im\varphi_Q}$. In the ideal BM bilayer, $C_3$ and $C_{2x}$ select a leading $\sin3\varphi_Q$ harmonic. It is even under $C_{2y}$, like $\Phi$, whereas a valley bias is odd. This harmonic therefore couples to $\Phi$ while symmetry forbids a uniform valley imbalance and a net moment. The relation $\mathcal C_m^{(-)}=-(-1)^m \mathcal C_m^{(+)}$ implies that the two valleys add for $m=3$. A regular expansion gives $\mathcal C_3=\alpha_3 Q^3+O(Q^5)$, with cubic coefficient $\alpha_3$. Full-BZ calculations support this dependence over the resolved range [Fig.~\ref{fig:fig2}(c)]. At 100\,meV, cancellations limit accuracy at the smallest momenta. Even at the higher photon energy, $Q_{\rm FF}L_M\simeq0.016$ at $\theta_2$. The beam thus selects the staggered pattern without resolving individual loops.

Two coherent modes with common polarization and windings differing by three select this harmonic through interference \cite{Yokoshi2026PRB}. For the $m=3$ projection, $C_3$ symmetry makes the symmetric part of the polarization tensor isotropic. Linear polarization thus gives the helicity-averaged coefficient even when the angular kernels differ. All angular components must share the in-plane polarization at the sample, which may require polarization compensation at high NA. For a mode of integer winding $\ell$, we normalize the radial profile $g_\ell$ by $\int_0^{Q_{\rm FF}}Q\,dQ\,|g_\ell(Q)|^2=1$. With positive-frequency field amplitudes $E_\ell$, we obtain
\begin{align}
\mathcal I_3&=\int_0^{Q_{\rm FF}}QdQ\,g_\ell g_{\ell+3}^* \mathcal C_3,\\
h_L&=2\operatorname{Re}[\eta_3 E_\ell E_{\ell+3}^*].\label{eq:drive}
\end{align}
Here $\eta_3=8\pi e^2\mathcal I_3/[\gamma(\hbar\omega)^2]$ includes spin and valley.

In the massless bilayer, $\mathcal C_3$ is purely imaginary in fixed crystal axes. For real radial profiles the force varies as $\sin\delta$, with $\delta=\arg E_{\ell+3}-\arg E_\ell$. The interference term is odd under $C_{2z}$ and $M_z$ is even. This symmetry forbids direct uniform magnetization in the selected channel to second order in the fields. The helicity-even force differs from the helicity-odd inverse Faraday effect \cite{vanderZiel1965PRL}, nonlinear optical and photogalvanic currents \cite{NagaosaMorimoto2022AnnPhys,Sipe2000PRB,Hosur2011PRB,deJuan2017NatCommun,Gao2020PRL}, and nonlinear Hall signals \cite{SodemannFu2015PRL,Ma2019Nature,Kang2019NatMater,Huang2023PRL_NLHE_GateSwitchable}. At the photon energy of Fig.~\ref{fig:fig3}(c), the top-layer mass changes the sine component at $Q_{\rm FF}$ by about $0.04\%$ or less at either angle. Its effect on the full pupil integral remains undetermined. The maps use the zero-mass sine component for $h_L$ in the finite-mass response $\delta\bm j^{\rm med}=(\partial_\Phi\bm j)\chi_\Phi h_L$. As the optical pattern rotates, the mediated circulation reverses at fixed stacking sites. Direct optical currents at fixed $\Phi$ are excluded.

Stronger electronic softening need not produce a larger magnetic signal. At neutrality, consider the same weak top-layer mass at $\theta_1$ and $\theta_2$. For equal force magnitudes, Eq.~\eqref{eq:central} predicts a larger $|\delta M_z^{\rm med}|$ at $\theta_1$ only if $\chi_{\Phi,1}/\chi_{\Phi,2}>|g_2/g_1|\simeq3.2$. Equal modal fields, however, can exert different forces. We use a Gaussian pupil \cite{supplement} with the optical parameters of Figs.~\ref{fig:fig2}(c) and \ref{fig:fig3}(c). The sine components of the force have opposite signs and $|h_{L,1}/h_{L,2}|\simeq5.1$. The ratio of mediated moment magnitudes at $\theta_1$ and $\theta_2$ is then $1.61\,r_2/r_1$.

For a single collective mode, the force and susceptibility cancel in the ratio $\delta M_z^{\rm med}/(p\,\delta C_-^{\rm med})$. Evaluating the moment and circulation on the same electronic states at neutrality gives $-21$ and $-115$ $\mu_B/({\rm cell}\,\mathrm{meV})$ at $\theta_1$ and $\theta_2$, respectively. If a second mode contributes with a different magnetic moment per unit circulation, this ratio can depend on the optical driving conditions \cite{supplement}. Measuring it requires a calibrated local current. At finite $p$, direct and mediated magnetization can transform identically under both a $\pi$ phase shift and layer exchange. These symmetries alone cannot distinguish the two mechanisms.

When electrons relax faster than the collective mode, magnetic measurements alone can test whether optical and magnetic driving excite the same slow mode. At fixed power we modulate $u=\sin\delta$ about $\delta=0$. The force changes by $h_s u$ to first order, where $h_s$ is the slope of $h_L$ at $u=0$. We then modulate $b_z$ at the same operating point. Both measurements use the same spatial weighting and calibrated transfer function. For $m=M_z/\mu_B$, the two total responses at modulation frequency $\Omega$ are
\begin{align}
 L(\Omega)&=\partial_u m=D_L(\Omega)+g h_s\chi_\Phi(\Omega),\nonumber\\
 K(\Omega)&=\partial_{b_z}m=D_B(\Omega)+g^2\chi_\Phi(\Omega).
\label{eq:total}
\end{align}
Here $\chi_\Phi(\Omega)$ is the differential susceptibility common to both drives, and $D_L,D_B$ are the responses with $\Phi$ held fixed. Frequency-independent backgrounds cancel when we subtract signals at two modulation frequencies. For constant $g\ne0$ and $h_s$, this gives
\begin{equation}
 \frac{L(\Omega_i)-L(\Omega_j)}{K(\Omega_i)-K(\Omega_j)}
 =\frac{h_s}{g}.
\label{eq:contrast}
\end{equation}
The ratio must be the same for every frequency pair with a nonzero denominator, regardless of the relaxation law. Three frequencies suffice to compare two pairs. A dispersive background or a second slow mode can change the ratio. Modes with identical dynamics can give a constant ratio, so agreement alone establishes neither a unique mode nor its current pattern.

For the same pupil and a positive-frequency amplitude of $3\,\mathrm{kV/m}$ per mode, the equivalent input fields $h_s/(\mu_B g)$ are $+0.60$ and $-0.037\,\mathrm{nT}$ at $\theta_1$ and $\theta_2$, respectively. Each field exerts the same force as a unit change in $u$. For an assumed stiffness $r=100\,\mathrm{meV/cell}$, the mediated moments are of order $10^{-15}\,\mu_B$ per cell. At $\theta_2$ we estimate a stray field of order $10^{-21}\,\mathrm T$ at a point $50\,\mathrm{nm}$ above the sheet and $50\,\mathrm{nm}$ laterally from its edge. Our estimate of the direct optical response includes only local orbital self-rotation. Valley contributions nearly cancel, preventing convergence \cite{supplement}. The relative strengths of the direct and mediated signals remain unresolved. Detectability by magnetic imaging or magneto-optics \cite{Huang2017NatureCrI3,Bocarsly2024ScienceMoireMagnetization,Thiel2019ScienceNV,Marchiori2022NatRevPhys} requires a separate sensitivity analysis.

In conclusion, the difference in circulation around AB and BA gives hidden electronic chirality a microscopic meaning in twisted bilayer graphene. Light can reverse the mediated circulation pattern even when symmetry forbids a net moment. Exchanging the layers distinguishes the magnetic response to a fixed chiral source from that to a fixed valley bias, provided the substrate potentials are also related by $C_{2y}$. By canceling frequency-independent backgrounds, Eq.~\eqref{eq:contrast} provides a test for a common slow mode using magnetic measurements alone.

This work was supported by the Japan Society for the Promotion of Science (JSPS) KAKENHI Grants No. JP22K04863, No. JP22H05131, and No. JP22H05132, and by the JSPS International Joint Research Program (JRP-LEAD with UKRI) under Grant No. JPJSJRP20241710.

\clearpage
\onecolumngrid
\setcounter{figure}{0}
\setcounter{table}{0}
\setcounter{equation}{0}
\renewcommand{\thefigure}{S\arabic{figure}}
\renewcommand{\thetable}{S\arabic{table}}
\renewcommand{\theequation}{S\arabic{equation}}
\renewcommand{\theHfigure}{S.\arabic{figure}}
\renewcommand{\theHtable}{S.\arabic{table}}
\renewcommand{\theHequation}{S.\arabic{equation}}
\setcounter{topnumber}{4}
\setcounter{bottomnumber}{3}
\setcounter{totalnumber}{6}
\renewcommand{\topfraction}{.9}
\renewcommand{\bottomfraction}{.8}
\renewcommand{\textfraction}{.1}
\renewcommand{\floatpagefraction}{.75}

\begin{center}{\Large\bfseries Supplemental Material: Optical selection of hidden electronic chirality in twisted bilayer graphene}\par\smallskip Nobuhiko Yokoshi\end{center}

\section*{I. Microscopic chiral vertex}

\subsection*{BM Hamiltonian and staggered source}

For twisted bilayer graphene (TBG), the Bistritzer--MacDonald (BM) model \cite{SM-Bistritzer2011PNAS} uses $\hbar v_F=658\,\mathrm{meV\,nm}$, intersublattice tunneling $w_1=110\,\mathrm{meV}$, same-sublattice tunneling $w_0=0.8w_1$, and graphene lattice constant $a_{\rm gr}=0.246\,\mathrm{nm}$. Here $v_F$ is the Dirac velocity, $K_{\rm gr}=4\pi/(3a_{\rm gr})$, and $k_\theta=2K_{\rm gr}\sin(\theta/2)$ at twist angle $\theta$.

In the positive-valley gauge, the momentum transfers are $\bm q_1=k_\theta(0,-1)$, $\bm q_2=k_\theta(\sqrt3/2,1/2)$ and $\bm q_3=k_\theta(-\sqrt3/2,1/2)$. The moir\'e reciprocal vectors are $\bm b_1=\bm q_2-\bm q_1$ and $\bm b_2=\bm q_3-\bm q_1$.
The three tunneling matrices are
\begin{equation}
T_j=
\begin{pmatrix}
w_0 & w_1e^{-i\alpha_j}\\
w_1e^{+i\alpha_j} & w_0
\end{pmatrix},
\label{eq:Tj}
\end{equation}
where $\alpha_1=0$, $\alpha_2=2\pi/3$ and $\alpha_3=-2\pi/3$. The basis momenta in the top and bottom layers are $\bm k+\bm G$ and $\bm k+\bm G+\bm q_1$, respectively, with $\bm G=m\bm b_1+n\bm b_2$ for integers $m,n$. The top-layer state at $\bm G$ couples to bottom-layer states at $\bm G$, $\bm G+\bm b_1$, and $\bm G+\bm b_2$ through $T_1,T_2,T_3$, respectively. The intralayer Dirac blocks are
\begin{equation}
h_{\ell,+}(\bm p)
=
-\hbar v_F
\left[
R\left(-\ell\frac{\theta}{2}\right)\bm p
\right]
\cdot
(\sigma_x,\sigma_y),
\label{eq:DiracBlock}
\end{equation}
where $\bm p$ is the intralayer wave vector, $R(\alpha)$ rotates an in-plane vector by $\alpha$, $\sigma_x,\sigma_y$ are sublattice Pauli matrices, and $\ell=+1,-1$ labels the top and bottom layers, respectively.

The real-space primitive vectors satisfy $\bm a_i\cdot\bm b_j=2\pi\delta_{ij}$. The moir\'e period is $L_M=a_{\rm gr}/[2\sin(\theta/2)]$ and the area per moir\'e unit cell is $A_M=\sqrt3 L_M^2/2$.
The tunneling matrix at zero source is $T_0(\bm r)=\sum_j T_j e^{i\bm q_j\cdot\bm r}$. An AB/BA-staggered phase gives $T_\Phi(\bm r)=e^{+i\Phi f_-(\bm r)}T_0(\bm r)=[1+i\Phi f_-(\bm r)]T_0(\bm r)+O(\Phi^2)$. The dimensionless chiral coordinate $\Phi$ is odd under time reversal. In the $(t,b)$ layer basis with plane waves $e^{i\bm p\cdot\bm r}$, $H_{\rm BM}=\left(\begin{smallmatrix}h_t&T_\Phi^\dagger\\T_\Phi&h_b\end{smallmatrix}\right)$. The convention for the bottom--top block fixes the sign of $\Phi$.

The real-space form factor is
\begin{equation}
f_-(\bm r)
=
\frac{2}{3\sqrt3}
\sum_{\nu=1}^{3}
\sin(\bm G_\nu\cdot\bm r),
\label{eq:fA}
\end{equation}
where $\bm G_1=\bm b_1$, $\bm G_2=\bm b_2-\bm b_1$ and $\bm G_3=-\bm b_2$. The stacking positions are $\bm r_{\rm AB}=(\bm a_1+2\bm a_2)/3$ and $\bm r_{\rm BA}=-\bm r_{\rm AB}$, so $f_-(\bm r_{\rm AB})=+1$ and $f_-(\bm r_{\rm BA})=-1$. The one-body vertex is $\Lambda=-D$, with $D=\partial_\Phi H_{\rm BM}|_{\Phi=0}$ and $H_0=H_{\rm BM}(0)$. In second quantization,
\begin{equation}
\hat\Lambda
=
-i
\int d^2r\,
f_-(\bm r)
\left[
\psi_b^\dagger(\bm r)
T_0(\bm r)
\psi_t(\bm r)
-
\mathrm{H.c.}
\right].
\label{eq:OloopReal}
\end{equation}
Here $\psi_t,\psi_b$ are layer field operators and H.c. denotes the Hermitian conjugate. The tunneling contribution to the time derivative of the bottom-layer number density $n_b=\psi_b^\dagger\psi_b$ gives
\[
\hat\Lambda=\hbar\int d^2r\, f_-(\bm r)\,(\partial_t n_b)_{\rm tun}.
\]
The local basis transformation $U={\rm diag}(1,e^{i\Phi f_-})$ removes the tunneling phase in $U^\dagger H(\Phi)U$ but adds $\Phi\,\nabla f_-\cdot\partial_{\bm k}h_b$ to the bottom-layer Dirac block. The source varies the tunneling at fixed intralayer hoppings. Section~II gives the resulting in-plane current response.

\subsection*{Band harmonics, crossing and valley symmetry}

For a nondegenerate eigenstate in band $n$, the diagonal vertex is $\Lambda_{n\bm k}=-\partial_\Phi\varepsilon_{n\bm k}|_0$, where $\varepsilon_{n\bm k}$ is the band energy. For Fig.~2(b) we evaluate $-\langle n\bm k|D|n\bm k\rangle$. In the gauge of Sec.~I, $\bm k_\Gamma=\bm q_2$. Starting from the upper flat band at $\theta_2=1.05^\circ$, we track the state by wave-function overlap as $\theta$ varies at $\Gamma$ and continue it to the ring $k=|\bm k-\bm k_\Gamma|=0.15 k_\theta$ of Fig.~2(b).

At $\theta_2$, the diagonal vertex satisfies $\Lambda(\varphi_k+2\pi/3)=\Lambda(\varphi_k)$ and $\Lambda(-\varphi_k)=-\Lambda(\varphi_k)$, where $\varphi_k$ is the azimuth about $\Gamma$. With the Fourier convention of the Letter, the third harmonic is $\lambda_3\simeq-i\,2.61\,\mathrm{meV}$. At $\theta_1=0.975^\circ$ its magnitude is $11.88\,\mathrm{meV}$. At $\theta_2$, $|\lambda_3|/k^3$ changes from $4.60$ to $4.94$ in units of $10^4\,\mathrm{meV\,nm^3}$ as $k/k_\theta$ decreases from 0.05 to 0.02, consistent with cubic scaling.

At $\Gamma$ the two central states have opposite $C_{2x}$ eigenvalues and cannot hybridize in the ideal BM model. Their energy ordering reverses between $0.975^\circ$ and $0.977^\circ$, with a crossing at $\theta_c\simeq0.97676^\circ$. We assign no single-band vertex at degeneracy.

Time reversal relates the valleys by $H_-(-\bm k,-\Phi)=H_+(\bm k,\Phi)^*$. Thus $\Lambda_-(-\bm k)=-\Lambda_+(\bm k)^*$ in the corresponding bases. For the diagonal elements on the ring, this relation gives $\lambda_m^{(-)}=-(-1)^m\lambda_m^{(+)}$.

\section*{II. Thermal circulation around AB and BA}
For the layer-summed in-plane charge current density $\bm j$, define $\widetilde{\bm j}=\bm j/(ev_F)$, with electron charge $-e$. Each circular contour of radius $R$ is oriented counterclockwise about a stacking center $\bm r_a$ ($a={\rm AB},{\rm BA}$). By Stokes' theorem, a Fourier component $\widetilde{\bm j}_{\bm G}e^{i\bm G\cdot\bm r}$ contributes
\[
i(G_x\widetilde j_{y,\bm G}-G_y\widetilde j_{x,\bm G})
e^{i\bm G\cdot\bm r_a}\,\frac{2\pi R J_1(GR)}{G},
\]
to the integral of $\widetilde{\bm j}$, where $G=|\bm G|$ and $J_1$ is the Bessel function of the first kind. The uniform component integrates to zero. Multiplying the sum and difference of the two contour operators by $L_M/2$ gives $C_\pm$. The in-plane current operator has no explicit $\Phi$ dependence. For the perturbation $-\Phi\Lambda$, the static circulation slopes at $\Phi=0$ are
\begin{equation}
c_\pm\equiv\partial_\Phi C_\pm=
\frac1{N_M}\sum_{mn\bm k}
\frac{f_m-f_n}{\varepsilon_n-\varepsilon_m}
\operatorname{Re}[(C_\pm)_{mn}^{*}\Lambda_{mn}].
\end{equation}
Here $m,n$ label bands at the same $\bm k$, $N_M$ is the number of cells, and $f_m=f(\varepsilon_m)$ is the Fermi distribution function at chemical potential $\mu$ and temperature $T$. The sums include both spins and valleys. For equal energies the quotient reduces to $-df/d\varepsilon$. Time reversal precludes a first-order shift of $\mu$ at fixed filling even in the presence of static sublattice masses. The table gives the slopes at neutrality, $10\,\mathrm K$ and $R=0.12L_M$, for top- and bottom-layer masses $(p_t,p_b)=(p,0)$.
\begin{center}
\begin{tabular}{rrrr}\toprule
$\theta$ (deg) & $p$ (meV) & $c_-$ & $c_+$\\\midrule
0.975 & 0 & 0.015545 & 0\\
0.975 & 0.5 & 0.015521 & 0.003110\\
1.05 & 0 & 0.008897 & 0\\
1.05 & 0.5 & 0.008887 & 0.001573\\\bottomrule
\end{tabular}
\end{center}
At zero mass, $c_->0$ at both angles for all tested radii from $0.08L_M$ to $0.20L_M$. At $p=0.5\,\mathrm{meV}$ the table gives $c_+/c_-=0.20$ and $0.18$. The circulations remain opposite but differ in magnitude.

For comparison, we omit the relative rotation of the Dirac matrices in Eq.~\eqref{eq:DiracBlock} and in the current operator while keeping the moir\'e geometry fixed. For uniform masses the particle--hole transformation $\mathcal P=\sigma_x\tau_y\mathsf K$ then maps $H(\Phi,p_t,p_b)$ to $-H(\Phi,p_b,p_t)$. Here $\tau_y$ acts on layers and $\mathsf K$ denotes complex conjugation. In the gauge of Sec.~I, $\mathcal P$ maps $\bm k$ to $-\bm k-\bm q_1$ modulo a moir\'e reciprocal vector.

Under $\mathcal P$, $C_-$ is even and $\Lambda$ is odd. Complementary occupations at neutrality give $c_-(p_t,p_b)=-c_-(p_b,p_t)$. The rotation $C_{2y}$ gives equality, so $c_-=0$ in this limit.

We recover this zero at both angles. At $\theta_2$ with a top-layer mass of $0.5\,\mathrm{meV}$, the magnetic slope $g_\Phi=\partial_\Phi(M_z/\mu_B)|_0$ is approximately $-0.51$ in both versions of the model. A finite $g_\Phi$ therefore does not imply a finite $c_-$. This comparison does not determine the optical force.

Replacing the contour and source vertices by operators $A,B$ defines the static response $\Pi_{AB}$ used in Sec.~III. The arrows in Figs.~2(a) and 3(c) show the transverse part of the current response,
$\bm j_T(\bm G)=\bm j(\bm G)-\bm G[\bm G\cdot\bm j(\bm G)]/G^2$
for $\bm G\ne0$, with the uniform component omitted. The projection leaves the curl and contour integrals unchanged. The unprojected response has a residual divergence-to-curl norm ratio of order $0.1$--$0.2$. Under refinement, finite-mass curl fields have normalized overlap above 0.999. The residual divergence limits the interpretation of the unprojected local current.

\section*{III. Electronic softening}
\subsection*{Matching a collective field to the source}
Exchange between moir\'e orbitals \cite{SM-LiuDai2021,SM-Po2018PRX,SM-YuanFu2018PRB,SM-Koshino2018PRX} allows complex bond amplitudes. Let $\hat\phi_{-,\bm R}$ be the difference between equally oriented AB and BA bond-current sums in cell $\bm R$, in units of a fixed current. For the illustrative interaction $-(J_-/2)\sum_{\bm R}\hat\phi_{-,\bm R}^2$ with $J_->0$, a uniform Hubbard--Stratonovich field $\Psi$ costs $\Psi^2/(2J_-)$ per cell and couples as $-\Psi\sum_{\bm R}\hat\phi_{-,\bm R}$ \cite{SM-ChaikinLubensky1995}.

With $\Psi=\mathcal E_\Phi\Phi$ the regular stiffness acquires a term $\mathcal E_\Phi^2/J_-$. We assume that the coupling projects onto $-\Phi\hat\Lambda$. Symmetry fixes neither $\mathcal E_\Phi$ nor $J_-$. The phase deformation has the expansion
\begin{equation}
H(\Phi)=H_0+\Phi D+\tfrac12\Phi^2 D_2+O(\Phi^3),\qquad
D_2=\partial_\Phi^2H|_0.
\end{equation}
For $T_\Phi=e^{i\Phi f_-}T_0$, the tunneling blocks of $D$ and $D_2$ are $if_-T_0$ and $-f_-^2T_0$. The linear source has $D_2=0$.
For fixed electron number $N_e$, $F_{\rm el}=(\Omega+\mu N_e)/N_M$ with grand potential $\Omega$. Differentiating the number constraint gives the last term below. We use $\Pi_D=\Pi_{\Lambda\Lambda}$ in the notation of Sec.~II.
\begin{align}
\mathcal S_\Phi&=-\partial_\Phi^2 F_{\rm el}|_{N_e,0}
=\Pi_D-\langle D_2\rangle-\frac{C_N^2}{\mathcal N_T},\\
\mathcal N_T&=\frac1{N_M}\sum_{n\bm k,s,\xi}(-f'_n),\qquad
C_N=\frac1{N_M}\sum_{n\bm k,s,\xi}(-f'_n)D_{nn}.
\end{align}
Here $f'_n=df/d\varepsilon|_{\varepsilon_n}$, $s,\xi$ label spin and valley, and $\langle D_2\rangle$ is the expectation value per cell. The trace over each degenerate subspace precedes the band decomposition. In the time-reversal-symmetric reference ensemble $C_N=0$, so the two source choices differ by the contact term alone.

\subsection*{Electronic curvature and convergence}
We integrate over the moir\'e Brillouin zone (BZ) at fixed excess filling $\nu$ per cell, with a common chemical potential for both spins and valleys.

For Fig.~2(d), refining the BZ integration and the basis changes the cooling contrast by at most $3.1$ and $0.30\,\mathrm{meV/cell}$, respectively, in the cases tested. At $\theta_1$ and $\theta_2$, direct free-energy derivatives agree with the band expression to within $3\times10^{-5}$ in relative terms.

\begin{figure}[!htbp]
\centering\includegraphics[width=.56\linewidth]{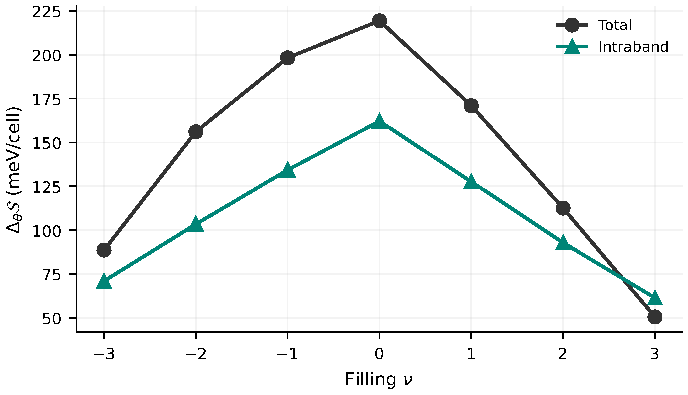}
\caption{Difference in electronic softening between $\theta_1$ and $\theta_2$ at $10\,\mathrm K$. The total includes the diagonal intraband term, the off-diagonal term, and the contact contribution $-\Delta\langle D_2\rangle$.}\label{fig:intra14}
\end{figure}

The intraband term is $\Pi_{\rm intra}=\mathcal N_T\overline{|D_{nn}|^2}_T$, with weights $-f'_n$. At neutrality and $10\,\mathrm K$, $\mathcal N_T$ is $2.28$ and $0.612\,\mathrm{meV}^{-1}$/cell at $\theta_1$ and $\theta_2$, respectively. The corresponding averages are $131.5$ and $225.6\,\mathrm{meV}^2$. The larger thermal weight at $\theta_1$ outweighs the smaller mean squared vertex. Taking $\theta_1$ minus $\theta_2$ gives $\Delta\Pi_{\rm intra}=162.07$, $\Delta\Pi_{\rm inter}=347.72$ and $\Delta\langle D_2\rangle=290.45$ in $\mathrm{meV/cell}$ [Fig.~\ref{fig:intra14}]. At degeneracy only the combined response is basis independent.

\begin{table}[!htbp]
\centering
\caption{Values underlying Figs.~3(a,b) at $10\,\mathrm K$. The phase-deformation softening $\mathcal S_\Phi$ at $p=0$ is in $\mathrm{meV/cell}$. The magnetic conversion at $p=0.5\,\mathrm{meV}$ on the top layer is in $\mu_B/({\rm cell}\,\mathrm{meV})$. Figure~3(b) plots the negative of the last two columns.}
\label{tab:filling14}
\begin{tabular}{rrrrr}\toprule
$\nu$ & $\mathcal S_\Phi(\theta_1)$ & $\mathcal S_\Phi(\theta_2)$ & $M_z/(p\Phi)$ at $\theta_1$ & $M_z/(p\Phi)$ at $\theta_2$ \\ \midrule
-3 & 257.02 & 168.48 & -0.254 & -0.203\\
-2 & 415.70 & 259.65 & -0.274 & -0.191\\
-1 & 500.48 & 302.24 & -0.301 & -0.437\\
0 & 518.19 & 298.85 & -0.322 & -1.022\\
1 & 474.56 & 303.63 & -0.331 & -0.426\\
2 & 374.43 & 261.91 & -0.323 & -0.179\\
3 & 221.96 & 171.46 & -0.298 & -0.192\\
\bottomrule
\end{tabular}
\end{table}

\section*{IV. Magnetic conversion and mediated response}
The term $p\Phi M_z$ in the Landau energy requires a perturbation vertex even under $C_{2x}$ and odd under $C_{2z}\mathcal T$, where $\mathcal T$ denotes time reversal and $C_{2i}$ a twofold rotation about axis $i$. We take $\tau_z=+1$ on the top layer and $\sigma_z=+1$ on sublattice A. The orbital moment per cell is $M_z$.
\begin{center}
\begin{tabular}{lcc}\toprule
Vertex & $C_{2x}$ & $C_{2z}\mathcal T$ \\\midrule
$D$ & $-$ & $+$\\
$M_z$ & $-$ & $-$\\
$\sigma_z$ & $-$ & $-$\\
$\tau_z$ & $-$ & $+$\\
$\tau_z\sigma_z$ & $+$ & $-$\\\bottomrule
\end{tabular}
\end{center}
Among the last three vertices, only $\tau_z\sigma_z$ has the required parities. A layer potential proportional to $\tau_z$ preserves $C_{2z}\mathcal T$. In a uniform top-layer mass, $\sigma_z$ and $\tau_z\sigma_z$ have equal coefficients. The mass term is $H_p=(p_s+p_a\tau_z)\sigma_z$ with $p_{s,a}=(p_t\pm p_b)/2$. A single mass $p$ denotes the top-layer geometry unless a layer pair is specified.

\subsection*{Orbital moment}
The calculation uses $v_\alpha=\partial H/\partial k_\alpha$ (energy times length) for $\alpha=x,y$, band indices $i,j$, $d=\varepsilon_j-\varepsilon_i>0$, $t=k_BT$ (Boltzmann constant $k_B$ and temperature $T$) and $G_i=t\log[1+\exp((\mu-\varepsilon_i)/t)]$. The orbital moment and Berry-curvature terms \cite{SM-Xiao2010RMP} give the dimensionless moment per cell
\begin{align}
m\equiv\frac{M_z}{\mu_B}&=\frac{1}{N_M}\sum_{\bm k,\xi,s}\sum_{i<j}
\frac{\operatorname{Im}[(v_x)_{ij}(v_y)_{ji}]}{\hbar^2/(2m_e)} W_{ij},\\
W_{ij}&=\frac{f_i+f_j}{d}-\frac{2(G_i-G_j)}{d^2}.
\end{align}
Here $m_e$ is the electron mass, $\mu_B$ is the Bohr magneton, and $\hbar^2/(2m_e)=38.10$\,meV\,nm$^2$. In the time-reversed valley partner, both $\Phi$ and the orbital moment change sign. With $f_c=f((\varepsilon_i+\varepsilon_j)/2)$, the small-gap expansion is $W_{ij}=d f_c(1-f_c)(1-2f_c)/(6t^2)+O(d^3)$. Pairs within a degenerate multiplet have zero weight. The remaining terms form a trace over the multiplet. The moment excludes spin.

\subsection*{Matched circulation and orbital moment}
For Table~\ref{tab:filling14}, refining the basis and BZ integration together changes $M_z/(p\Phi)$ by less than $0.63\%$. Including the quadratic source term $\Phi^2D_2/2$ changes this ratio by less than $0.01\%$ across the angle and filling combinations.

For a direct comparison of the two responses in Eq.~(6) of the Letter, $C_-$ and $M_z$ are evaluated with the same eigenvectors of $H_0+\Phi D+H_p$. As $\Phi\to0$, $C_-/\Phi$ approaches the slope $c_-$ of Sec.~II. The table gives weak-source estimates at neutrality, $10\,\mathrm K$ and $R=0.12L_M$. The last two columns are in $\mu_B/({\rm cell}\,\mathrm{meV})$.
\begin{center}
\begin{tabular}{rrrrr}\toprule
$\theta$ (deg) & $p$ (meV) & $C_-/\Phi$ & $M_z/(p\Phi)$ & $M_z/(p C_-)$\\\midrule
0.975 & 0.5 & 0.015510 & $-0.3223$ & $-20.78$\\
1.050 & 0.5 & 0.008886 & $-1.0222$ & $-115.03$\\
0.975 & 0.1 & 0.015544 & $-0.3205$ & $-20.62$\\
1.050 & 0.1 & 0.008897 & $-1.0259$ & $-115.30$\\
\bottomrule
\end{tabular}
\end{center}
As $p,\Phi\to0$, the last column approaches $\mathcal T_{M\Phi}/c_-$, with $\mathcal T_{M\Phi}=\partial_p\partial_\Phi M_z|_0$. Reducing both mass and source changes this ratio by less than $1\%$ at either angle. It depends on the contour and is invariant under rescaling of $\Phi$ because both derivatives scale identically.

\subsection*{Uniform masses and a valley bias}
The valley bias $-\xi V$ ($\xi=\pm1$) shifts the energies by $-V$ in the valley of Sec.~I and by $+V$ in its partner. The shift enters both the occupations and $G_i$. The equilibrium derivative with respect to $V$ does not determine the photoinduced valley population.
Within one valley, $C_{2x}$ exchanges layers and sublattices. The rotation $C_{2z}$ exchanges valleys and sublattices. For weak uniform masses, the leading linear responses are
\[
m=A(p_t-p_b)\Phi+B(p_t+p_b)V+\cdots,\qquad
C_-=c_-\Phi+O\big((p_t^2-p_b^2)V\big)+\cdots .
\]
Here $A,B$ are response coefficients. Both magnetic slopes have cubic corrections in the masses. Symmetry permits a free-energy term proportional to $\Phi V$ at order $p_s p_a$. A one-layer mass therefore allows a small valley contribution to $C_-$.

For Fig.~2(a), we apply each weak source $X=\Phi,V$ separately and estimate $g_X$ from $m/X$. At $\theta_2$, neutrality, $10\,\mathrm K$ and $p=0.5\,\mathrm{meV}$, the unnormalized magnetic slopes and circulation ratios are
\begin{center}
\begin{tabular}{crrrr}\toprule
$(p_t,p_b)/p$ & $g_\Phi$ & $g_V$ ($\mathrm{meV}^{-1}$) & $C_-/\Phi$ & $C_-/V$ ($\mathrm{meV}^{-1}$)\\\midrule
$(1,0)$ & $-0.51108$ & $0.08563$ & $0.008886$ & $+2.73\times10^{-7}$\\
$(0,1)$ & $+0.51108$ & $0.08563$ & $0.008886$ & $-2.73\times10^{-7}$\\
$(1,1)$ & $0$ & $0.17116$ & $0.008858$ & $0$\\
$(1,-1)$ & $-1.02402$ & $0$ & $0.008893$ & $0$\\
\bottomrule
\end{tabular}
\end{center}
The zeros follow from symmetry. Figure~3(b) plots $-\mu_B g_\Phi/p$ for a top-layer mass.

\subsection*{Finite and unequal masses}
The forbidden slopes $g_\Phi(p,p)$ and $g_V(p,-p)$ remain zero within numerical accuracy for the masses tested. Table~\ref{tab:mass} gives the allowed slopes and changes in softening.

\begin{table}[!htbp]
\centering
\caption{Uniform sublattice masses at $\theta_2$, neutrality and $10\,\mathrm K$. Each pair specifies $(p_t,p_b)$. The mass $p$ is in meV and $g_V$ in $\mathrm{meV}^{-1}$. The last three columns give $\Delta_p\mathcal S=\mathcal S_\Phi(p_t,p_b)-\mathcal S_\Phi(0,0)$ in $\mathrm{meV/cell}$. The reference is the neutral $\theta_2$ entry in Table~\ref{tab:filling14}.}
\label{tab:mass}
\begin{tabular}{rrrrrr}\toprule
$p$ & $g_\Phi(p,-p)$ & $g_V(p,p)$ & $\Delta_p\mathcal S(p,0)$ & $\Delta_p\mathcal S(p,p)$ & $\Delta_p\mathcal S(p,-p)$\\\midrule
0.5 & $-1.024$ & 0.171 & $-0.34$ & $-1.25$ & $-0.11$\\
1 & $-2.046$ & 0.341 & $-1.35$ & $-4.92$ & $-0.42$\\
2 & $-4.073$ & 0.672 & $-5.29$ & $-18.61$ & $-1.69$\\
3.62 & $-7.273$ & 1.166 & $-16.37$ & $-52.32$ & $-5.43$\\
5 & $-9.873$ & 1.528 & $-29.11$ & $-83.92$ & $-10.11$\\
10 & $-17.854$ & 2.308 & $-82.34$ & $-164.46$ & $-35.02$\\
\bottomrule
\end{tabular}
\end{table}

\begin{figure}[!htbp]
\centering
\includegraphics[width=.96\linewidth]{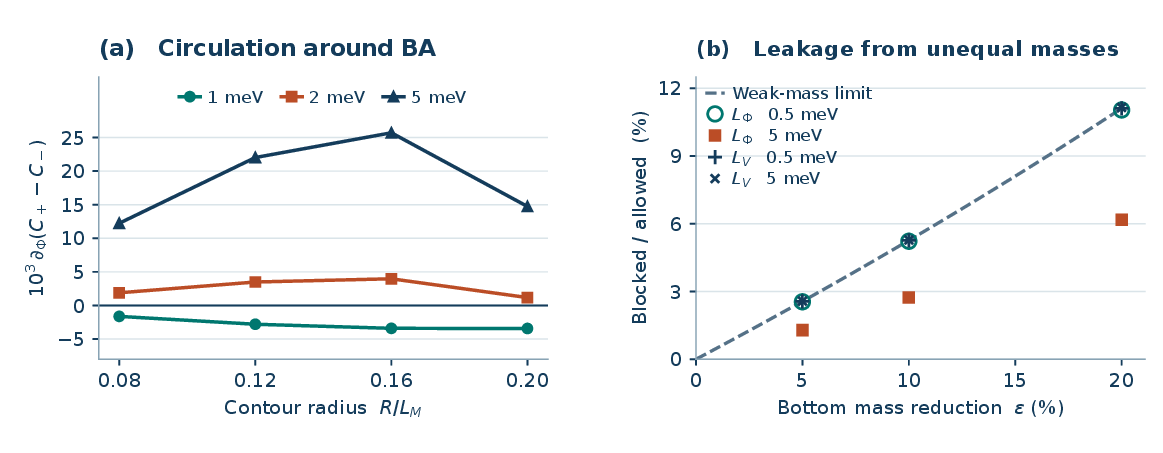}
\caption{(a) BA circulation slope versus contour radius for $(p_t,p_b)=(p,-p)$. The AB slope is positive for all points shown. (b) Ratios for unequal mass magnitudes. Both $L_V$ curves nearly coincide with $L_\Phi$ at $p=0.5\,\mathrm{meV}$. The dashed line gives the weak-mass limit.}
\label{fig:mass}
\end{figure}

For opposite masses, $g_V=0$ does not fix the relative signs of the circulations induced by $\Phi$. With $(p_t,p_b)=(2,-2)$\,meV, the AB and BA slopes $c_++c_-$ and $c_+-c_-$ are $0.02156$ and $0.00349$ at $R=0.12L_M$. At $R=0.20L_M$ they are $0.01694$ and $0.00117$ [Fig.~\ref{fig:mass}(a)]. The BA slope at this radius remains positive under basis refinement. At both radii $c_+>c_->0$, so the circulations have the same sign but a finite difference.

For unequal mass magnitudes, let $p_t=p>0$ and $p_b=\pm q$, with $q=(1-\epsilon)p$. The ratios compare nominally forbidden and allowed configurations at fixed source and mass magnitudes,
\[
L_\Phi=\left|\frac{g_\Phi(p,q)}{g_\Phi(p,-q)}\right|,\qquad
L_V=\left|\frac{g_V(p,-q)}{g_V(p,q)}\right|.
\]
Both ratios approach $\epsilon/(2-\epsilon)$ in the weak-mass limit. At $p=0.5$\,meV and $\epsilon=0.10$ they are $5.23\%$ and $5.26\%$, respectively. At $p=5$\,meV the ratios are $2.74\%$ and $5.28\%$. These ratios do not determine the relative source strengths under illumination.

\subsection*{Periodic interface potentials}
We model the hexagonal boron nitride (hBN) potential using the TBG moir\'e reciprocal vectors $\bm G_j$ of Sec.~I. For momentum transfer $\bm G_j$ (column minus row), the top-layer block is
\[
 U_j=C_0\mathbb 1+C_z\sigma_z+C_{AB}
 (\sigma_x\cos\alpha_j+\sigma_y\sin\alpha_j),
 \qquad U_{-\bm G_j}=U_j^\dagger .
\]
Using the relaxed interface parameters of Ref.~\cite{SM-Jung2017} in the present convention, the uniform mass is 3.62\,meV and
\[
 (C_0,C_z,C_{AB})=(7.03\,e^{i134.54^\circ},\,6.85\,e^{i60.14^\circ},\,12.94\,e^{-i13.81^\circ})\ {\rm meV}.
\]
The common periodicity is a model assumption. The two moir\'e patterns can be incommensurate \cite{SM-Shi2021}.
Applying $C_{2y}$ moves the full interface from top to bottom. This changes $g_\Phi$ from $-1.394$ to $+1.394$ while leaving $g_V=2.513\,\mathrm{meV}^{-1}$ and $C_-/\Phi=0.02817$ unchanged.

For two interfaces we take the bottom potential to be the $C_{2y}$ image of the top one for equal masses and the $C_{2x}$ image for opposite masses. Symmetry gives $g_\Phi=0$ for equal masses and $g_V=0$ for opposite masses. Translating only the bottom pattern by $\bm d=(\bm a_1+2\bm a_2)/3$ multiplies its periodic blocks by $e^{i\bm G_j\cdot\bm d}$. This preserves $C_3$ but breaks the twofold rotations, giving $g_\Phi=-7.85$ for equal masses and $g_V=2.61\,\mathrm{meV}^{-1}$ for opposite masses. These tests use static sources. We did not recalculate the optical force for periodic potentials.

\subsection*{Relaxed stiffness}
For a uniform top-layer mass, the Landau energy per cell before relaxation of the moment $m$ is
\[
F=\tfrac12 a(p)\Phi^2+\tfrac14 b\Phi^4+\tfrac12 r_m m^2
-\lambda p\Phi m-h_L\Phi-b_zm .
\]
Here $a(p)$ is the chiral stiffness at fixed $m$, $b$ the quartic coefficient, $r_m$ the magnetic stiffness and $\lambda$ the coupling. The optical force $h_L$ enters as a quasistatic source, and $b_z=\mu_B B_z$ for a perpendicular field $B_z$. Minimizing over $m$ for $r_m>0$ gives $m=(\lambda p\Phi+b_z)/r_m$. Thus $g=\lambda p/r_m$, $\mathcal T_{M\Phi}=\mu_B\lambda/r_m$ and $r=a(p)-\lambda^2p^2/r_m$. The stiffness $r$ in Eq.~(5) of the Letter already includes this relaxation.

\begin{figure}[!htbp]
\centering
\includegraphics[width=.91\linewidth]{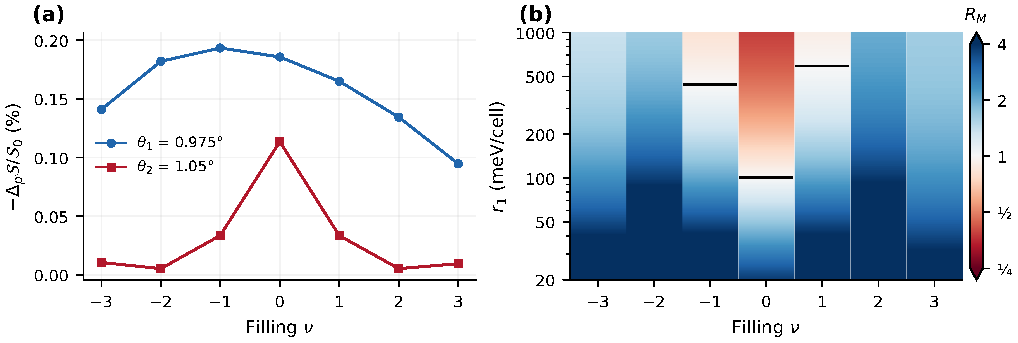}
\caption{(a) Relative reduction of softening for a top-layer mass $p=0.5\,\mathrm{meV}$, with $\mathcal S_0=\mathcal S_\Phi(0,0)$. (b) Moment ratio at equal forces and regular stiffnesses. Black lines mark $R_M=1$. The color scale saturates above $R_M=4$. Both panels use $10\,\mathrm K$.}
\label{fig:feedback}
\end{figure}

To isolate the effect of the electronic softening, we hold all other contributions to $r$ fixed and set $r=r_0-\Delta_p\mathcal S$, where $r_0$ is the stiffness at zero mass. For $(p_t,p_b)=(10,-10)\,\mathrm{meV}$ and $r_0=100\,\mathrm{meV/cell}$, Table~\ref{tab:mass} gives $\chi_\Phi(p_t,p_b)/\chi_\Phi(0,0)=r_0/r=0.74$. Figure~\ref{fig:feedback}(a) shows the fractional change in softening for a weak top-layer mass.

For the same weak top-layer mass at both twist angles and equal force magnitudes, the ratio of mediated moment magnitudes at $\theta_1$ and $\theta_2$ is $R_M=\rho_M r_2/r_1$, where $\rho_M=|\mathcal T_{M\Phi}(\theta_1)/\mathcal T_{M\Phi}(\theta_2)|$ and $r_i=r(\theta_i)$. At equal regular stiffness, $r_2=r_1+\Delta_\theta\mathcal S$ to leading order in $p$, with $\Delta_\theta\mathcal S=\mathcal S_\Phi(\theta_1)-\mathcal S_\Phi(\theta_2)$ from Table~\ref{tab:filling14}. For $\rho_M<1$, $R_M>1$ requires
\[
 0<r_1<\frac{\rho_M\Delta_\theta\mathcal S}{1-\rho_M}.
\]
At neutrality this gives $r_1<101\,\mathrm{meV/cell}$ [Fig.~\ref{fig:feedback}(b)].

\section*{V. Finite-momentum optical driving}
\subsection*{Density-matrix response and symmetry}
For an in-plane photon wave vector $\bm Q$ and carrier frequency $\omega$, the initial and final states lie at $\bm k_{i,f}=\bm k\mp\bm Q/2$. Let $\mathcal{V}_{fi}$ be the matrix element of the component of $\partial_{\bm k}H$ along the polarization between these states. In the rotating-wave approximation, the optical and dc relaxation widths $\Gamma_{\rm opt}$ and $\gamma$ are in energy units. Factoring out the field amplitude gives the optical coherence $X$, dc sources $S_{f,i}$, scaled density matrices $R_{f,i}$ and force kernel $\mathcal K$
\begin{align}
X_{fi}&=\frac{(f_i-f_f)\mathcal{V}_{fi}}{E-(\varepsilon_f-\varepsilon_i)+i\Gamma_{\rm opt}},\qquad E=\hbar\omega,\\
S_f&=-\frac{i}{2\pi}(\mathcal{V} X^\dagger-X\mathcal{V}^\dagger),\qquad
S_i=-\frac{i}{2\pi}(\mathcal{V}^\dagger X-X^\dagger \mathcal{V}),\\
R_{f/i,nm}&=\frac{\gamma S_{f/i,nm}}{\gamma+i(\varepsilon_n-\varepsilon_m)},\\
\mathcal K&=\operatorname{Tr}(\Lambda_f R_f)+\operatorname{Tr}(\Lambda_i R_i).
\end{align}
Here $f_i,f_f$ are the initial and final occupations, $\Lambda_i,\Lambda_f$ the corresponding force vertices and $n,m$ band indices at the same endpoint. The kernel per spin in valley $\xi$ is $K^{(\xi)}(\bm Q)=N_M^{-1}\sum_{\bm k}\mathcal K^{(\xi)}(\bm k,\bm Q)$, in $\mathrm{meV}^2\,\mathrm{nm}^2$. Scalar relaxation preserves covariance under basis changes within degenerate subspaces. The identity $\operatorname{Tr} S_f+\operatorname{Tr} S_i=0$ ensures conservation of total particle number. It does not establish local charge conservation or electromagnetic gauge invariance of the optical response. Smooth energy weights suppress transitions far from the active bands. Widening the energy window changes each aperture-edge value in Table~\ref{tab:optical_radial} by less than $6\%$.

For the helicity average $K_{\rm even}$, define $\mathcal C_3=(2\pi)^{-1}\int_0^{2\pi}d\varphi_Q\,K_{\rm even}e^{-3i\varphi_Q}$, with $\varphi_Q$ the azimuth of $\bm Q$.
For helicity $\zeta=\pm1$, we project $(v_x+i\zeta v_y)/\sqrt2$ between endpoint states. The helicity average equals the mean of the $x$ and $y$ responses. In a threefold-symmetric structure, the symmetric polarization tensor $P$ of the $m=3$ projection is invariant under rotation $R$ by $2\pi/3$. Specifically, $e^{3i(2\pi/3)}=1$ implies $R^T P R=P$. Thus $P$ is proportional to the identity even if the unprojected kernel depends on the direction of $\bm Q$.

At zero mass, $C_{2x}$ relates the kernels $K_\zeta$ for opposite helicities by $K_\zeta(\varphi_Q)=-K_{-\zeta}(-\varphi_Q)$. The helicity-even third harmonic is imaginary and the helicity-odd one real. For the helicity average, $C_{2z}$ relates valleys by $\mathcal K^{(-)}(-\bm k,-\bm Q)=-\mathcal K^{(+)}(\bm k,\bm Q)$. The factor $(-1)^m$ from reversing $\bm Q$ then cancels the minus sign for $m=3$. A uniform one-layer mass preserves $C_3$ but breaks the valley relation at fixed mass. We therefore include both valleys explicitly at finite mass.

For a positive-frequency vector potential $A_+$, the force per cell and flavor is $(2\pi|a_L|^2/\gamma)K^{(\xi)}$, where $a_L=eA_+/\hbar$ and $|a_L|=e|E_+|/E$ for electric-field amplitude $E_+$. The real field has peak amplitude $2|E_+|$ for linear polarization.

We compare $p=0$ and a top-layer mass $p=0.5\,\mathrm{meV}$ at neutrality using the $300\,\mathrm{meV}$ conditions of Table~\ref{tab:optical_radial}. At $Q_{\rm FF}$ we find fractional changes in $|\operatorname{Im}\mathcal C_3|$ of $-0.039\%$ and $+0.0058\%$ at $\theta_1$ and $\theta_2$, respectively. The sign of the small correction at $\theta_2$ is sensitive to the BZ integration. The corresponding finite-mass ratios $|\operatorname{Re}\mathcal C_3/\operatorname{Im}\mathcal C_3|$ are $4.6\times10^{-5}$ and $1.3\times10^{-5}$. The comparison at the edge does not bound the mass dependence of the pupil integral. Figure~3(c) uses the zero-mass sine coefficient.

\subsection*{Phase selection and backgrounds}
For the modes with integer windings $\ell=0,3$ and positive-frequency amplitudes $E_\ell$, the relative phase is $\delta=\arg E_3-\arg E_0$ in fixed crystal axes. With complex optical coupling $\eta_3$ defined below, the interference force is
\[
h_L=2|E_0E_3|\left[\operatorname{Re}\eta_3\cos\delta+
\operatorname{Im}\eta_3\sin\delta\right].
\]
For a measured quantity $X$ at fixed powers, the sine and cosine components are $[X(+\pi/2)-X(-\pi/2)]/2$ and $[X(0)-X(\pi)]/2$, respectively. Single-mode exposures check for offsets. A sample-plane polarization varying with $\varphi_Q$ can mix additional harmonics into the signal.

Let $h_{\rm bg}$ denote the phase-independent force. At $\delta=0$ the cosine component also shifts the operating point $\bar\Phi$, so that
\[
 r\bar\Phi+b\bar\Phi^3=h_{\rm bg}+2|E_0E_3|\operatorname{Re}\eta_3 .
\]
Here $r,b$ are the relaxed Landau coefficients. The derivative of the cosine term vanishes at $\delta=0$. Phase differencing removes the constant offset but retains its effect on the differential susceptibility $(r+3b\bar\Phi^2)^{-1}$.

\subsection*{Finite-aperture projection and convergence}
The winding-difference projection \cite{SM-Yokoshi2026PRB} of the third harmonic $\mathcal C_3$ per spin and valley extends to $Q_{\rm FF}={\rm NA}\,E/(\hbar c)$, with numerical aperture NA and light speed $c$. For $x=Q/Q_{\rm FF}$ and a Gaussian pupil of dimensionless width $f_{\rm pup}$, the $\ell=0,3$ modes have radial overlap
\begin{equation}
w_{f_{\rm pup}}(x)=\frac{x^4e^{-2x^2/f_{\rm pup}^2}}{\sqrt{\left(\int_0^1 dx\,x e^{-2x^2/f_{\rm pup}^2}\right)\left(\int_0^1 dx\,x^7e^{-2x^2/f_{\rm pup}^2}\right)}}.
\end{equation}
The radial integral is $\mathcal I_3=\int_0^1 dx\,w_{f_{\rm pup}}(x)\mathcal C_3(xQ_{\rm FF})$. The optical coupling $\eta_3=8\pi e^2\mathcal I_3/(\gamma E^2)$ includes the two spins and two valleys. The factor of two from interference enters $h_L$ separately. For a reference area $A$ enclosing the beam, the positive-frequency modal amplitudes in the sample plane are normalized by
\[
\frac{1}{A}\int_A d^2r\,|\bm E_+(\bm r)|^2
=\int_0^{Q_{\rm FF}}Q\,dQ\int_0^{2\pi}\frac{d\varphi_Q}{2\pi}
\left|\sum_{\ell=0,3} E_\ell g_\ell(Q)e^{i\ell\varphi_Q}\right|^2
=|E_0|^2+|E_3|^2 .
\]
Each radial profile satisfies $\int_0^{Q_{\rm FF}} Q\,dQ\,|g_\ell(Q)|^2=1$. The convention gives an area-averaged force on a uniform mode for negligible clipping and common polarization. A local response to a nonuniform beam additionally requires the spatial susceptibility and sample geometry. Refining the radial integration changes the result by at most $1.2\%$ for the tested widths. This does not bound the error of the electronic integral.

At $100\,\mathrm{meV}$, cancellations limit the accuracy of the kernel at the smallest $Q$.

\begin{table}[!htbp]
\centering
\caption{Signed third harmonic at the aperture edge and its pupil-weighted integral for the four cases in Fig.~2(c). At charge neutrality and $10\,\mathrm K$, we use $p=0$, $\mathrm{NA}=0.8$, $\gamma=\Gamma_{\rm opt}=5\,\mathrm{meV}$ and $f_{\rm pup}=0.5$. Units are $\mathrm{meV}^2\,\mathrm{nm}^2$ per spin and valley.}
\label{tab:optical_radial}
\begin{tabular}{rrcc}\toprule
$\theta$ (deg) & $E$ (meV) & $\operatorname{Im}\mathcal C_3(Q_{\rm FF})$ & $\operatorname{Im}\mathcal I_3$\\\midrule
0.975 & 100 & $-4.23\times10^{-5}$ & $-4.55\times10^{-6}$\\
0.975 & 300 & $-5.21\times10^{-2}$ & $-5.53\times10^{-3}$\\
1.05 & 100 & $-5.65\times10^{-5}$ & $-6.13\times10^{-6}$\\
1.05 & 300 & $+1.02\times10^{-2}$ & $+1.08\times10^{-3}$\\
\bottomrule
\end{tabular}
\end{table}

\subsection*{Conditional signal scale}
At equal modal fields and $\delta=\pi/2$, the ratio $R_M$ of Sec.~IV acquires the additional factor $|\operatorname{Im}\mathcal I_{3,1}/\operatorname{Im}\mathcal I_{3,2}|$. This factor is $5.10$ at $300\,\mathrm{meV}$ before rounding the entries in Table~\ref{tab:optical_radial}. For these optical conditions, take $|E_\ell|=3\,\mathrm{kV/m}$ per mode, $|a_\ell|=e|E_\ell|/(\hbar\omega)$, a top-layer mass $p=0.5\,\mathrm{meV}$ and relaxed stiffnesses $r_1=r_2=100\,\mathrm{meV/cell}$. Using the zero-mass optical force and the weak-mass conversion coefficients gives, in order of increasing angle,
\begin{align*}
h_L&=(16\pi/\gamma)|a_0 a_3|\operatorname{Im}\mathcal I_3
\simeq(-5.56,+1.09)\times10^{-12}\ \mathrm{meV/cell},\\
\delta M_z^{\rm med}&\simeq(+8.96,-5.57)\times10^{-15}\ \mu_B/\mathrm{cell}.
\end{align*}
The induced $|\delta\Phi|=|h_L|/r$ is below $6\times10^{-14}$ for both angles.

A uniform sheet moment $\delta M_z^{\rm med}/A_M$ terminating at a straight edge produces the field of a line current. At height and lateral distance both equal to $z$, $|B_z|=\mu_0|\delta M_z^{\rm med}|/(4\pi z A_M)$, where $\mu_0$ is the vacuum permeability. This gives about $7\times10^{-22}\,\mathrm T$ at $\theta_2$ and $z=50\,\mathrm{nm}$. At fixed optical geometry and relaxation widths, the moment and edge field scale as $|E_0 E_3|/r$ in the linear regime of the collective mode. A tenfold increase in both field amplitudes would therefore increase the signal a hundredfold. This estimate neglects screening, heating, saturation and the finite beam profile.

\section*{VI. Sensitivity to twist-angle variation and heterostrain}
At neutrality and $10\,\mathrm K$, we average $1/r(\theta)$ uniformly over $\theta_0\pm\Delta\theta$, keeping the regular stiffness fixed. Here $r(\theta)=r_0+\mathcal S_\Phi(\theta_0)-\mathcal S_\Phi(\theta)$ and $r_0=100\,\mathrm{meV/cell}$. For $\Delta\theta=0.005^\circ,0.01^\circ,0.02^\circ$, the averages in units of $1/r_0$ are 0.989, 0.960, 0.859 at $\theta_0=\theta_1$ and 1.017, 1.050, 1.191 at $\theta_0=\theta_2$. This local approximation assumes positive stiffness and neglects coupling between domains.

Uniform heterostrain consists of opposite uniaxial strains in the two layers with Poisson ratio 0.16. The model includes the affine moir\'e geometry and a strain gauge shift with Gr\"uneisen parameter 3.14. Relaxation minimizes the sum of the in-plane elastic and first-harmonic stacking energies \cite{SM-NamKoshino2017PRB,SM-Bi2019PRB,SM-KoshinoNam2020PRB}. The Lam\'e constants are 350 and 780\,eV/nm$^2$, and the AA--AB stacking energy difference is 18.9\,meV/atom. Interlayer phases depend on displacement. The model assumes a phenomenological stacking-dependent spacing modulation of 0.025\,nm and an exponential tunneling decay length of $0.184a_{\rm gr}$. The reference BM Hamiltonian already includes a reduced $w_0$. We therefore add only the strain-induced changes in relaxed tunneling, the pseudogauge field and the source. For $0.1\%$ relative strain along the reference axis, the table gives $\mathcal S_\Phi$ in meV/cell.
\begin{center}
\begin{tabular}{rrr}\toprule
$\theta$ (deg) & unstrained & strained\\\midrule
0.975 & 518.19 & 82.87\\
1.05 & 298.85 & 146.33\\\bottomrule
\end{tabular}
\end{center}
For the same $r_0$, the strained-to-unstrained susceptibility ratios are 0.187 and 0.396 in order of increasing angle. The contour derivatives around displaced stacking centers are $c_-=0.00350$ and 0.00493, with $c_+=0$ at $p=0$. Using relaxed tunneling directly for both the strained and unstrained models instead gives strained curvatures about $97\%$ of the unstrained values at either angle. The ordering by angle thus depends on the relaxation model. Uniaxial strain generally breaks $C_3$. The calculation excludes strain-dependent velocity tensors, self-consistent out-of-plane relaxation and optical driving under strain.

\section*{VII. Tests of a single slow mode}
\subsection*{Differences between modulation frequencies}
At $\delta=0$, differentiation with respect to $u=\sin\delta$ selects the sine component. The two drives probe the same operating point. Here $\Omega$ denotes the modulation frequency and $\omega$ the optical carrier frequency. The signal estimates in Sec.~V neglect the light-induced shift of the operating point.

Let $L=\partial_u m$ and $K=\partial_{b_z}m$ be the total optical and magnetic responses. The corresponding responses at fixed $\Phi$ are $D_L$ and $D_B$. For two modulation frequencies, $\Delta A=A(\Omega_i)-A(\Omega_j)$. For constant readout coefficient $g$ and force per unit modulation $h_s$ over the frequency window, the single-coordinate model gives
\[
\Delta L-\frac{h_s}{g}\Delta K=\Delta D_L-\frac{h_s}{g}\Delta D_B.
\]
For nonzero $h_s,g,\Delta K$, the relative systematic error in the slope is below $\epsilon$ if
$|\Delta D_L-(h_s/g)\Delta D_B|<\epsilon |(h_s/g)\Delta K|$. A small denominator amplifies noise. Diffusion, heating and spin dynamics can make the backgrounds frequency dependent.

At neutrality, Sec.~IV gives $g=(-0.16115,-0.51108)$ for a top-layer mass $p=0.5\,\mathrm{meV}$. With $h_s$ from Sec.~V and $\mu_B=0.05788\,\mathrm{meV/T}$, the equivalent input fields are $h_s/(\mu_B g)=(0.596,-0.0368)\,\mathrm{nT}$. They exert the same generalized force as a unit sine modulation. Section~V gives the stray field produced by the induced moment.

\subsection*{Local orbital self-rotation in a single-ring model}
To assess one contribution to $D_L$, we evaluate local orbital self-rotation on the ring $Q=Q_{\rm FF}$ at $\theta_2$ and $p=0.5\,\mathrm{meV}$ using the optical parameters of the $300\,\mathrm{meV}$ rows in Table~\ref{tab:optical_radial}. We evaluate the force and self-rotation from the same driven density on this ring. The estimates in Sec.~V use the pupil integral.

For transition energy $d=\varepsilon_f-\varepsilon_i$ and spectral half-width $W$, the jump matrix is
\[
 B_{fi}=\sqrt{\frac{\Gamma_{\rm opt}w(d)}{2\pi}}\,
\frac{E}{d}\frac{\mathcal{V}_{fi}}{E-d+i\Gamma_{\rm opt}},
 \qquad w(d)=\cos^2\!\frac{\pi(d-E)}{2W}
 \quad (|d-E|<W),
\]
and vanishes outside this window. The calculation sums over both linear polarizations. The sources $S_f=Bf_i B^\dagger-\{BB^\dagger,f_f\}/2$ and its partner conserve the pair trace, with $\{A,B\}=AB+BA$. The partner exchanges the endpoints and replaces $B$ by $B^\dagger$. Within each local band group, $R$ follows the scalar relaxation formula of Sec.~V. Near-degenerate states are grouped before angular projection.

For a band group $G$ and its complement $C$, let $P_G,P_C$ be the projectors and $H_G,H_C$ the projected Hamiltonians. With $v_j=\partial_{k_j}H$ and $V_j=P_G v_jP_C$, we solve $X_jH_C-H_GX_j=V_j$ and form $Z=X_xV_y^\dagger+V_xX_y^\dagger$. The self-rotation matrix in Bohr magnetons is $(Z-Z^\dagger)/[4i\hbar^2/(2m_e)]$, where $m_e$ is the electron mass. We trace this matrix and $\Lambda$ separately against $R$ and average the imaginary parts of the third harmonics over valleys. The time-reversed valley has conjugate matrix elements and the same retarded prescription.

Cancellations between valleys make the self-rotation contribution sensitive to the integration. Its sign and magnitude change under refinement. This calculation omits current redistribution and gives no bound on the full direct magnetization or its size relative to the mediated response.

\subsection*{A second current pattern with the same symmetry}
The two-coordinate model replaces $\Phi f_-$ by $\Phi_1 f_1+\Phi_2 f_2$ with
\[
 f_a(\bm r)=\frac{2}{3\sqrt3}\sum_{j=1}^3\sin(a\bm G_j\cdot\bm r),\qquad a=1,2 .
\]
Both harmonics have mean square $2/9$ and the same rotation parities, with $f_2({\rm AB})=-1$. Here the indices 1 and 2 label harmonics at a single twist angle. The second vertex is a derivative with respect to $\Phi_2$, distinct from the second derivative $D_2$ in Sec.~III. For the top-layer mass in Fig.~2(a), we apply the weak-source procedure of Sec.~IV to each harmonic. At $\theta_2$ we obtain
\[
 S=\begin{pmatrix}c_1&c_2\\g_1&g_2\end{pmatrix}
 \simeq\begin{pmatrix}0.008886&0.018154\\-0.51108&-0.46850\end{pmatrix},
\quad c_a=\partial_{\Phi_a}C_-,\quad g_a=\partial_{\Phi_a}m .
\]
The two moments per unit circulation are $g_1/c_1=-57.51$ and $g_2/c_2=-25.81$, so $\det S\ne0$.

The columns of $\mathsf H=(\bm h_A,\bm h_B)$ are the optical forces for two weak drives with the same static susceptibility $\bm\chi$. The mediated responses $(C_i,m_i)$ are the columns of $S\bm\chi\mathsf H$. Taking the determinant gives, for $C_A C_B\ne0$,
\[
 \frac{m_B}{C_B}-\frac{m_A}{C_A}
=\frac{\det S\,\det\bm\chi\,\det\mathsf H}{C_A C_B}.
\]
For independent forces and $\det\bm\chi\ne0$, the ratios differ even when the two modes mix. A rank-one response gives the same finite ratio for both drives.

For the magnetic test in Eq.~(10) of the Letter, consider two uncoupled modes with optical forces $h_a$ per unit modulation, magnetic couplings $g_a$ and frequency-independent backgrounds. The corresponding ratio is
\[
\frac{\Delta_{ij}L}{\Delta_{ij}K}=
\frac{\sum_{a=1}^2 g_a h_a\,\Delta_{ij}\chi_{aa}}{\sum_{a=1}^2 g_a^2\,\Delta_{ij}\chi_{aa}},
\qquad \Delta_{ij}\chi=\chi(\Omega_i)-\chi(\Omega_j).
\]
If the two susceptibilities have proportional frequency dependences, or if the optical force vector is parallel to the magnetic coupling vector, this ratio is independent of the frequency pair wherever defined. Agreement between pairs is therefore a necessary but insufficient condition for a single mode under these assumptions.

\makeatletter
\let\SMoriginalLabel\label
\let\SMoriginalRef\ref
\def\label#1{\def\SMlabelarg{#1}\def\SMlastbib{LastBibItem}\ifx\SMlabelarg\SMlastbib\SMoriginalLabel{LastSMBibItem}\else\SMoriginalLabel{#1}\fi}
\def\NAT@bibsetnum#1{\setlength{\topsep}{\z@}\NATx@bibsetnum{\ref{LastSMBibItem}}}
\makeatother


\begin{thebibliography}{99}
\interlinepenalty=10000

\bibitem{Haldane1988PRL2015}%
F. D. M. Haldane,
Model for a quantum Hall effect without Landau levels: Condensed-matter realization of the ``parity anomaly'',
\doijournal{10.1103/PhysRevLett.61.2015}{Phys. Rev. Lett. \textbf{61}, 2015--2018 (1988)}.

\bibitem{Varma2014JPCM505701}%
C. M. Varma,
Pseudogap in cuprates in the loop-current ordered state,
\doijournal{10.1088/0953-8984/26/50/505701}{J. Phys.: Condens. Matter \textbf{26}, 505701 (2014)}.

\bibitem{Pershoguba2013PRL047005}%
S. S. Pershoguba, K. Kechedzhi, and V. M. Yakovenko,
Proposed chiral texture of the magnetic moments of unit-cell loop currents in the pseudogap phase of cuprate superconductors,
\doijournal{10.1103/PhysRevLett.111.047005}{Phys. Rev. Lett. \textbf{111}, 047005 (2013)}.

\bibitem{Nagaosa2010RMP}%
N. Nagaosa, J. Sinova, S. Onoda, A. H. MacDonald, and N. P. Ong,
Anomalous Hall effect,
\doijournal{10.1103/RevModPhys.82.1539}{Rev. Mod. Phys. \textbf{82}, 1539--1592 (2010)}.

\bibitem{Xiao2010RMP}%
D. Xiao, M.-C. Chang, and Q. Niu,
Berry phase effects on electronic properties,
\doijournal{10.1103/RevModPhys.82.1959}{Rev. Mod. Phys. \textbf{82}, 1959--2007 (2010)}.

\bibitem{LiuDai2021}%
J. Liu and X. Dai,
Theories for the correlated insulating states and quantum anomalous Hall effect phenomena in twisted bilayer graphene,
\doijournal{10.1103/PhysRevB.103.035427}{Phys. Rev. B \textbf{103}, 035427 (2021)}.

\bibitem{Andrei2021NRM}%
E. Y. Andrei, D. K. Efetov, P. Jarillo-Herrero, A. H. MacDonald, K. F. Mak, T. Senthil, E. Tutuc, A. Yazdani, and A. F. Young,
The marvels of moir\'e materials,
\doijournal{10.1038/s41578-021-00284-1}{Nat. Rev. Mater. \textbf{6}, 201--206 (2021)}.

\bibitem{Balents2020NatPhys}%
L. Balents, C. R. Dean, D. K. Efetov, and A. F. Young,
Superconductivity and strong correlations in moir\'e flat bands,
\doijournal{10.1038/s41567-020-0906-9}{Nat. Phys. \textbf{16}, 725--733 (2020)}.

\bibitem{Dean2013Nature12186}%
C. R. Dean, L. Wang, P. Maher, C. Forsythe, F. Ghahari, Y. Gao, J. Katoch, M. Ishigami, P. Moon, M. Koshino, T. Taniguchi, K. Watanabe, K. L. Shepard, J. Hone, and P. Kim,
Hofstadter's butterfly and the fractal quantum Hall effect in moir\'e superlattices,
\doijournal{10.1038/nature12186}{Nature \textbf{497}, 598--602 (2013)}.

\bibitem{Ponomarenko2013Nature12187}%
L. A. Ponomarenko, R. V. Gorbachev, G. L. Yu, D. C. Elias, R. Jalil, A. A. Patel, A. Mishchenko, A. S. Mayorov, C. R. Woods, J. R. Wallbank, M. Mucha-Kruczy\'nski, B. A. Piot, M. Potemski, I. V. Grigorieva, K. S. Novoselov, F. Guinea, V. I. Fal'ko, and A. K. Geim,
Cloning of Dirac fermions in graphene superlattices,
\doijournal{10.1038/nature12187}{Nature \textbf{497}, 594--597 (2013)}.

\bibitem{Cao2018CI}%
Y. Cao, V. Fatemi, A. Demir, S. Fang, S. L. Tomarken, J. Y. Luo, J. D. Sanchez-Yamagishi, K. Watanabe, T. Taniguchi, E. Kaxiras, R. C. Ashoori, and P. Jarillo-Herrero,
Correlated insulator behaviour at half-filling in magic-angle graphene superlattices,
\doijournal{10.1038/nature26154}{Nature \textbf{556}, 80--84 (2018)}.

\bibitem{Cao2018SC}%
Y. Cao, V. Fatemi, S. Fang, K. Watanabe, T. Taniguchi, E. Kaxiras, and P. Jarillo-Herrero,
Unconventional superconductivity in magic-angle graphene superlattices,
\doijournal{10.1038/nature26160}{Nature \textbf{556}, 43--50 (2018)}.

\bibitem{Yankowitz2019Science}%
M. Yankowitz, S. Chen, H. Polshyn, Y. Zhang, K. Watanabe, T. Taniguchi, D. Graf, A. F. Young, and C. R. Dean,
Tuning superconductivity in twisted bilayer graphene,
\doijournal{10.1126/science.aav1910}{Science \textbf{363}, 1059--1064 (2019)}.

\bibitem{Oh2021Nature}%
M. Oh, K. P. Nuckolls, D. Wong, R. L. Lee, X. Liu, K. Watanabe, T. Taniguchi, and A. Yazdani,
Evidence for unconventional superconductivity in twisted bilayer graphene,
\doijournal{10.1038/s41586-021-04121-x}{Nature \textbf{600}, 240--245 (2021)}.

\bibitem{Sharpe2019Scienceaaw3780}%
A. L. Sharpe, E. J. Fox, A. W. Barnard, J. Finney, K. Watanabe, T. Taniguchi, M. A. Kastner, and D. Goldhaber-Gordon,
Emergent ferromagnetism near three-quarters filling in twisted bilayer graphene,
\doijournal{10.1126/science.aaw3780}{Science \textbf{365}, 605--608 (2019)}.

\bibitem{Nuckolls2020Nature}%
K. P. Nuckolls, M. Oh, D. Wong, B. Lian, K. Watanabe, T. Taniguchi, B. A. Bernevig, and A. Yazdani,
Strongly correlated Chern insulators in magic-angle twisted bilayer graphene,
\doijournal{10.1038/s41586-020-3028-8}{Nature \textbf{588}, 610--615 (2020)}.

\bibitem{Yokoshi2026PRB}%
N. Yokoshi and A. Kato,
Optical vortex probe of loop-current chirality in moir\'e materials,
\doijournal{10.1103/dlgp-bgbb}{Phys. Rev. B \textbf{113}, 245303 (2026)}.

\bibitem{Ohlendorf2026PRL}
R. Ohlendorf, L. Buiarelli, H. M. L. Noad, A. P. Mackenzie, R. M. Fernandes, T. Birol, J. Schmalian, and E. Gati,
Probing multipolar order in the candidate altermagnet MnF$_2$ through the elastocaloric effect under strain,
\doijournal{10.1103/svrz-315w}{Phys. Rev. Lett. \textbf{137}, 056702 (2026)}.

\bibitem{Tzschaschel2017PRB}%
C. Tzschaschel, K. Otani, R. Iida, T. Shimura, H. Ueda, S. G\"unther, M. Fiebig, and T. Satoh,
Ultrafast optical excitation of coherent magnons in antiferromagnetic NiO,
\doijournal{10.1103/PhysRevB.95.174407}{Phys. Rev. B \textbf{95}, 174407 (2017)}.

\bibitem{Bistritzer2011PNAS}%
R. Bistritzer and A. H. MacDonald,
Moir\'e bands in twisted double-layer graphene,
\doijournal{10.1073/pnas.1108174108}{Proc. Natl. Acad. Sci. U.S.A. \textbf{108}, 12233--12237 (2011)}.

\bibitem{LiuDai2020npj}%
J. Liu and X. Dai,
Anomalous Hall effect, magneto-optical properties, and nonlinear optical
properties of twisted graphene systems,
\doijournal{10.1038/s41524-020-0299-4}{npj Comput. Mater. \textbf{6}, 57 (2020)}.

\bibitem{Jung2017}
J. Jung, E. Laksono, A. M. DaSilva, A. H. MacDonald, M. Mucha-Kruczy\'nski, and S. Adam,
Moir\'e band model and band gaps of graphene on hexagonal boron nitride,
\doijournal{10.1103/PhysRevB.96.085442}{Phys. Rev. B \textbf{96}, 085442 (2017)}.

\bibitem{Shi2021}
J. Shi, J. Zhu, and A. H. MacDonald,
Moir\'e commensurability and the quantum anomalous Hall effect in twisted bilayer graphene on hexagonal boron nitride,
\doijournal{10.1103/PhysRevB.103.075122}{Phys. Rev. B \textbf{103}, 075122 (2021)}, erratum
\doijournal{10.1103/PhysRevB.110.039901}{Phys. Rev. B \textbf{110}, 039901 (2024)}.

\bibitem{Po2018PRX}%
H. C. Po, L. Zou, A. Vishwanath, and T. Senthil,
Origin of Mott insulating behavior and superconductivity in twisted bilayer graphene,
\doijournal{10.1103/PhysRevX.8.031089}{Phys. Rev. X \textbf{8}, 031089 (2018)}.

\bibitem{YuanFu2018PRB}%
N. F. Q. Yuan and L. Fu,
Model for the metal-insulator transition in graphene superlattices and beyond,
\doijournal{10.1103/PhysRevB.98.045103}{Phys. Rev. B \textbf{98}, 045103 (2018)}.

\bibitem{Koshino2018PRX}%
M. Koshino, N. F. Q. Yuan, T. Koretsune, M. Ochi, K. Kuroki, and L. Fu,
Maximally localized Wannier orbitals and the extended Hubbard model for twisted bilayer graphene,
\doijournal{10.1103/PhysRevX.8.031087}{Phys. Rev. X \textbf{8}, 031087 (2018)}.

\bibitem{ChaikinLubensky1995}%
P. M. Chaikin and T. C. Lubensky,
\doijournal{10.1017/CBO9780511813467}{\textit{Principles of Condensed Matter Physics}}
(Cambridge University Press, Cambridge, 1995).

\bibitem{NamKoshino2017PRB}%
N. N. T. Nam and M. Koshino,
Lattice relaxation and energy band modulation in twisted bilayer graphene,
\doijournal{10.1103/PhysRevB.96.075311}{Phys. Rev. B \textbf{96}, 075311 (2017)}.

\bibitem{GuineaWalet2019PRB}%
F. Guinea and N. R. Walet,
Continuum models for twisted bilayer graphene: Effect of lattice deformation and hopping parameters,
\doijournal{10.1103/PhysRevB.99.205134}{Phys. Rev. B \textbf{99}, 205134 (2019)}.

\bibitem{KoshinoNam2020PRB}%
M. Koshino and N. N. T. Nam,
Effective continuum model for relaxed twisted bilayer graphene and moir\'e electron-phonon interaction,
\doijournal{10.1103/PhysRevB.101.195425}{Phys. Rev. B \textbf{101}, 195425 (2020)}.

\bibitem{Kazmierczak2021NatMater}%
N. P. Kazmierczak, M. Van Winkle, C. Ophus, K. C. Bustillo,
S. Carr, H. G. Brown, J. Ciston, T. Taniguchi, K. Watanabe,
and D. K. Bediako,
Strain fields in twisted bilayer graphene,
\doijournal{10.1038/s41563-021-00973-w}{Nat. Mater. \textbf{20}, 956--963 (2021)}.

\bibitem{Bi2019PRB}%
Z. Bi, N. F. Q. Yuan, and L. Fu,
Designing flat bands by strain,
\doijournal{10.1103/PhysRevB.100.035448}{Phys. Rev. B \textbf{100}, 035448 (2019)}.

\bibitem{supplement}%
See Supplemental Material for the microscopic model, circulation response, electronic softening, magnetic conversion, optical driving, strain sensitivity and tests of a single slow mode.

\bibitem{Allen1992PRA}%
L. Allen, M. W. Beijersbergen, R. J. C. Spreeuw, and J. P. Woerdman,
Orbital angular momentum of light and the transformation of Laguerre--Gaussian laser modes,
\doijournal{10.1103/PhysRevA.45.8185}{Phys. Rev. A \textbf{45}, 8185--8189 (1992)}.

\bibitem{YaoPadgett2011AOP}%
A. M. Yao and M. J. Padgett,
Orbital angular momentum: origins, behavior and applications,
\doijournal{10.1364/AOP.3.000161}{Adv. Opt. Photon. \textbf{3}, 161--204 (2011)}.

\bibitem{Zhao2025Nanophotonics4311}%
J. Zhao, K. Kizaki, A. Taguchi, M. Ono, S. Hirayama, and T. Omatsu,
Surface relief formation with light possessing multiple vortices,
\doijournal{10.1515/nanoph-2025-0387}{Nanophotonics \textbf{14}, 4311--4322 (2025)}.

\bibitem{Quinteiro2010PRB}%
G. F. Quinteiro and P. I. Tamborenea,
Twisted-light-induced optical transitions in semiconductors: Free-carrier quantum kinetics,
\doijournal{10.1103/PhysRevB.82.125207}{Phys. Rev. B \textbf{82}, 125207 (2010)}.

\bibitem{Watzel2016SciRep}%
J. W{\"a}tzel and J. Berakdar,
Centrifugal photovoltaic and photogalvanic effects driven by structured light,
\doijournal{10.1038/srep21475}{Sci. Rep. \textbf{6}, 21475 (2016)}.

\bibitem{Quinteiro2022RMP035003}%
G. F. Quinteiro Rosen, P. I. Tamborenea, and T. Kuhn,
Interplay between optical vortices and condensed matter,
\doijournal{10.1103/RevModPhys.94.035003}{Rev. Mod. Phys. \textbf{94}, 035003 (2022)}.

\bibitem{Farias2013EPJB}%
M. B. Far\'ias, G. F. Quinteiro, and P. I. Tamborenea,
Photoexcitation of graphene with twisted light,
\doijournal{10.1140/epjb/e2013-40621-2}{Eur. Phys. J. B \textbf{86}, 432 (2013)}.

\bibitem{Ishii2019JPCS_OV_TMD}%
S. Ishii, N. Yokoshi, and H. Ishihara,
Optical selection rule of monolayer transition metal dichalcogenide by an optical vortex,
\doijournal{10.1088/1742-6596/1220/1/012056}{J. Phys.: Conf. Ser. \textbf{1220}, 012056 (2019)}.

\bibitem{Saito2021PCCP17271}%
R. Saito, M. S. Ukhtary, S. Wang, and N. T. Hung,
Selection rule for Raman spectra of two-dimensional materials using circularly-polarized vortex light,
\doijournal{10.1039/D1CP02209A}{Phys. Chem. Chem. Phys. \textbf{23}, 17271--17278 (2021)}.

\bibitem{Goto2021NJP_OAM_SpinSpin}%
Y. Goto, H. Ishihara, and N. Yokoshi,
Twisted light-induced spin--spin interaction in a chiral helimagnet,
\doijournal{10.1088/1367-2630/abf613}{New J. Phys. \textbf{23}, 053004 (2021)}.

\bibitem{vanderZiel1965PRL}%
J. P. van der Ziel, P. S. Pershan, and L. D. Malmstrom,
Optically-induced magnetization resulting from the inverse Faraday effect,
\doijournal{10.1103/PhysRevLett.15.190}{Phys. Rev. Lett. \textbf{15}, 190 (1965)}.

\bibitem{NagaosaMorimoto2022AnnPhys}%
N. Nagaosa,
Nonlinear optical responses in noncentrosymmetric quantum materials,
\doijournal{10.1016/j.aop.2022.169146}{Ann. Phys. (N.Y.) \textbf{447}, 169146 (2022)}.

\bibitem{Sipe2000PRB}%
J. E. Sipe and A. I. Shkrebtii,
Second-order optical response in semiconductors,
\doijournal{10.1103/PhysRevB.61.5337}{Phys. Rev. B \textbf{61}, 5337--5352 (2000)}.

\bibitem{Hosur2011PRB}%
P. Hosur,
Circular photogalvanic effect on topological insulator surfaces: Berry-curvature-dependent response,
\doijournal{10.1103/PhysRevB.83.035309}{Phys. Rev. B \textbf{83}, 035309 (2011)}.

\bibitem{deJuan2017NatCommun}%
F. de Juan, A. G. Grushin, T. Morimoto, and J. E. Moore,
Quantized circular photogalvanic effect in Weyl semimetals,
\doijournal{10.1038/ncomms15995}{Nat. Commun. \textbf{8}, 15995 (2017)}.

\bibitem{Gao2020PRL}%
Y. Gao, Y. Zhang, and D. Xiao,
Tunable layer circular photogalvanic effect in twisted bilayers,
\doijournal{10.1103/PhysRevLett.124.077401}{Phys. Rev. Lett. \textbf{124}, 077401 (2020)}.

\bibitem{SodemannFu2015PRL}%
I. Sodemann and L. Fu,
Quantum nonlinear Hall effect induced by Berry curvature dipole in time-reversal invariant materials,
\doijournal{10.1103/PhysRevLett.115.216806}{Phys. Rev. Lett. \textbf{115}, 216806 (2015)}.

\bibitem{Ma2019Nature}%
Q. Ma, S.-Y. Xu, H. Shen, D. MacNeill, V. Fatemi, T.-R. Chang, A. M. Mier Valdivia, S. Wu, Z. Du, C.-H. Hsu, S. Fang, Q. D. Gibson, K. Watanabe, T. Taniguchi, R. J. Cava, E. Kaxiras, H.-Z. Lu, H. Lin, L. Fu, N. Gedik, and P. Jarillo-Herrero,
Observation of the nonlinear Hall effect under time-reversal-symmetric conditions,
\doijournal{10.1038/s41586-018-0807-6}{Nature \textbf{565}, 337--342 (2019)}.

\bibitem{Kang2019NatMater}%
K. Kang, T. Li, E. Sohn, J. Shan, and K. F. Mak,
Nonlinear anomalous Hall effect in few-layer WTe$_2$,
\doijournal{10.1038/s41563-019-0294-7}{Nat. Mater. \textbf{18}, 324--328 (2019)}.

\bibitem{Huang2023PRL_NLHE_GateSwitchable}%
M. Huang, Z. Wu, X. Zhang, X. Feng, Z. Zhou, S. Wang, Y. Chen, C. Cheng, K. Sun, Z. Y. Meng, and N. Wang,
Intrinsic nonlinear Hall effect and gate-switchable Berry curvature sliding in twisted bilayer graphene,
\doijournal{10.1103/PhysRevLett.131.066301}{Phys. Rev. Lett. \textbf{131}, 066301 (2023)}.

\bibitem{Huang2017NatureCrI3}%
B. Huang, G. Clark, E. Navarro-Moratalla, D. R. Klein, R. Cheng,
K. L. Seyler, D. Zhong, E. Schmidgall, M. A. McGuire, D. H. Cobden,
W. Yao, D. Xiao, P. Jarillo-Herrero, and X. Xu,
Layer-dependent ferromagnetism in a van der Waals crystal down to the monolayer limit,
\doijournal{10.1038/nature22391}{Nature \textbf{546}, 270--273 (2017)}.

\bibitem{Bocarsly2024ScienceMoireMagnetization}%
M. Bocarsly, M. Uzan, I. Roy, S. Grover, J. Xiao, Z. Dong,
M. Labendik, A. Uri, M. E. Huber, Y. Myasoedov, K. Watanabe,
T. Taniguchi, B. Yan, L. S. Levitov, and E. Zeldov,
De Haas--van Alphen spectroscopy and magnetic breakdown in moir\'e graphene,
\doijournal{10.1126/science.adh3499}{Science \textbf{383}, 42--48 (2024)}.

\bibitem{Thiel2019ScienceNV}%
L. Thiel, Z. Wang, M. A. Tschudin, D. Rohner, I. Guti\'errez-Lezama,
N. Ubrig, M. Gibertini, E. Giannini, A. F. Morpurgo, and P. Maletinsky,
Probing magnetism in 2D materials at the nanoscale with single-spin microscopy,
\doijournal{10.1126/science.aav6926}{Science \textbf{364}, 973--976 (2019)}.

\bibitem{Marchiori2022NatRevPhys}%
E. Marchiori, L. Ceccarelli, N. Rossi, L. Lorenzelli, C. L. Degen, and M. Poggio,
Nanoscale magnetic field imaging for 2D materials,
\doijournal{10.1038/s42254-021-00380-9}{Nat. Rev. Phys. \textbf{4}, 49--60 (2022)}.

\end{thebibliography}

\begin{thebibliography}{99}
\setlength{\itemsep}{0pt}
\setlength{\parsep}{0pt}

\bibitem{SM-Bistritzer2011PNAS}%
R. Bistritzer and A. H. MacDonald,
Moir\'e bands in twisted double-layer graphene,
\doijournal{10.1073/pnas.1108174108}{Proc. Natl. Acad. Sci. U.S.A. \textbf{108}, 12233--12237 (2011)}.

\bibitem{SM-LiuDai2021}%
J. Liu and X. Dai,
Theories for the correlated insulating states and quantum anomalous Hall effect phenomena in twisted bilayer graphene,
\doijournal{10.1103/PhysRevB.103.035427}{Phys. Rev. B \textbf{103}, 035427 (2021)}.

\bibitem{SM-Po2018PRX}%
H. C. Po, L. Zou, A. Vishwanath, and T. Senthil,
Origin of Mott insulating behavior and superconductivity in twisted bilayer graphene,
\doijournal{10.1103/PhysRevX.8.031089}{Phys. Rev. X \textbf{8}, 031089 (2018)}.

\bibitem{SM-YuanFu2018PRB}%
N. F. Q. Yuan and L. Fu,
Model for the metal-insulator transition in graphene superlattices and beyond,
\doijournal{10.1103/PhysRevB.98.045103}{Phys. Rev. B \textbf{98}, 045103 (2018)}.

\bibitem{SM-Koshino2018PRX}%
M. Koshino, N. F. Q. Yuan, T. Koretsune, M. Ochi, K. Kuroki, and L. Fu,
Maximally localized Wannier orbitals and the extended Hubbard model for twisted bilayer graphene,
\doijournal{10.1103/PhysRevX.8.031087}{Phys. Rev. X \textbf{8}, 031087 (2018)}.

\bibitem{SM-ChaikinLubensky1995}%
P. M. Chaikin and T. C. Lubensky,
\doijournal{10.1017/CBO9780511813467}{\textit{Principles of Condensed Matter Physics}}
(Cambridge University Press, Cambridge, 1995).

\bibitem{SM-Xiao2010RMP}%
D. Xiao, M.-C. Chang, and Q. Niu,
Berry phase effects on electronic properties,
\doijournal{10.1103/RevModPhys.82.1959}{Rev. Mod. Phys. \textbf{82}, 1959--2007 (2010)}.

\bibitem{SM-Jung2017}%
J. Jung, E. Laksono, A. M. DaSilva, A. H. MacDonald, M. Mucha-Kruczy\'nski, and S. Adam,
Moir\'e band model and band gaps of graphene on hexagonal boron nitride,
\doijournal{10.1103/PhysRevB.96.085442}{Phys. Rev. B \textbf{96}, 085442 (2017)}.

\bibitem{SM-Shi2021}%
J. Shi, J. Zhu, and A. H. MacDonald,
Moir\'e commensurability and the quantum anomalous Hall effect in twisted bilayer graphene on hexagonal boron nitride,
\doijournal{10.1103/PhysRevB.103.075122}{Phys. Rev. B \textbf{103}, 075122 (2021)}, erratum
\doijournal{10.1103/PhysRevB.110.039901}{Phys. Rev. B \textbf{110}, 039901 (2024)}.

\bibitem{SM-Yokoshi2026PRB}%
N. Yokoshi and A. Kato,
Optical vortex probe of loop-current chirality in moir\'e materials,
\doijournal{10.1103/dlgp-bgbb}{Phys. Rev. B \textbf{113}, 245303 (2026)}.

\bibitem{SM-NamKoshino2017PRB}%
N. N. T. Nam and M. Koshino,
Lattice relaxation and energy band modulation in twisted bilayer graphene,
\doijournal{10.1103/PhysRevB.96.075311}{Phys. Rev. B \textbf{96}, 075311 (2017)}.

\bibitem{SM-Bi2019PRB}%
Z. Bi, N. F. Q. Yuan, and L. Fu,
Designing flat bands by strain,
\doijournal{10.1103/PhysRevB.100.035448}{Phys. Rev. B \textbf{100}, 035448 (2019)}.

\bibitem{SM-KoshinoNam2020PRB}%
M. Koshino and N. N. T. Nam,
Effective continuum model for relaxed twisted bilayer graphene and moir\'e electron-phonon interaction,
\doijournal{10.1103/PhysRevB.101.195425}{Phys. Rev. B \textbf{101}, 195425 (2020)}.

\end{thebibliography}
\end{document}